\documentclass[twocolumn,astrosymb,times]{aastex701}
\usepackage{rotating}
\usepackage{booktabs}
\usepackage{textcomp, gensymb}
\usepackage{tabularx}
\usepackage{amsmath}
\usepackage{placeins}
\usepackage{textgreek}

\newcommand{\rev}[1]{#1}

\shortauthors{P\'erez Paolino et al.}

\begin{document}

\title{When Starspots Masquerade as Cool Accretion: Reinterpreting Continuum Excess Emission and Accretion Rates in Young Stars} %

\correspondingauthor{Facundo P\'erez Paolino}
\author[0000-0002-4128-7867, gname=Facundo, sname=P\'erez Paolino]{Facundo P\'erez Paolino}
\affiliation{Department of Astronomy, California Institute of Technology, 1216 East California Blvd, Pasadena, CA 91125, USA}
\email[show]{fperezpa@caltech.edu}
\author{Lynne A. Hillenbrand}
\affiliation{Department of Astronomy, California Institute of Technology, 1216 East California Blvd, Pasadena, CA 91125, USA}
\email{lah@astro.caltech.edu}

\author[0000-0001-8642-5867]{Jeffrey S. Bary}
\email{jbary@colgate.edu}
\affiliation{Colgate University, 13 Oak Dr, Hamilton, NY 13346, USA}

\received{2026 July 17}
\revised{2026 October 22}
\accepted{2026 October 26}
\published{2026 December 10}
\submitjournal{ApJ}

\begin{abstract}
Mass accretion rates of classical T~Tauri stars are commonly derived by decomposing flux-calibrated ultraviolet (UV)–optical spectra into a stellar template plus an accretion-shock continuum. While this framework has enabled large surveys, it often yields physically puzzling solutions, in which cool ($\sim$3000–4000~K) accretion components cover tens of percent of the stellar surface and dominate the inferred accretion luminosity. In this study, we revisit the ODYSSEUS UV–near-IR (NIR) sample using a self-consistent spectral decomposition that explicitly includes starspots alongside accretion shocks and warm inner-disk emission. Accounting for starspots systematically alters the inferred accretion solutions. We find a median accretion shock temperature of $T_{\rm shock}\approx7300$~K (16th--84th percentile range 5300--9100~K) and a median hotspot covering fraction of $f_{\rm acc}\approx1\%$ (16th--84th percentile range 0.4\%--8\%), without requiring the spatially extended, low-energy-density columns of previously published analyses. These values translate into accretion luminosities that are higher by a median of 0.47~dex. Extinction estimates change for all stars, substantially for some, with a median increase of $\Delta A_V=0.46$~mag. These revisions propagate into mass accretion rates, yielding systematically higher $\dot{M}$ and a steeper $\dot{M}$--$M_{\star}$ scaling with $\dot{M}\propto M_\star^{1.47}$. We show that scaling spotted WTTS templates at a single optical wavelength can imprint an artificial red excess, redistributing UV accretion power into apparently cooler, larger-area continuum components. This suggests that much of the widely reported ``cool, large-area'' accretion component in UV–optical analyses can arise from template mismatch, and that accurate accretion energetics require explicit treatment of starspots in UV–NIR spectral decomposition.
\end{abstract}


\section{Introduction}
Pre–main-sequence (PMS) stars represent the adolescent stage of stellar evolution, as stars contract toward the main sequence while actively accreting material from their surrounding circumstellar disks \citep{Hartmann2016}. Within the standard magnetospheric accretion paradigm, disk material is truncated at several stellar radii and channeled along magnetic field lines onto the stellar surface, where it impacts at near free-fall velocities and generates localized accretion shocks \citep{Calvet1998}. This is observed through strong hydrogen and helium emission lines \citep{Edwards1994}, as well as excess continuum emission at blue and red wavelengths produced by accretion shocks and heated inner disk regions \citep{Natta01_reconsideration_disk}. The mass accretion rate, $\dot{M}$, sets the rate of stellar growth, the energetic output of the accretion shocks, and the timescale over which circumstellar disks are depleted. Therefore, reliable measurements of $\dot{M}$ underpin a wide range of inferences about early stellar evolution, disk lifetimes, and the conditions under which planetary systems form.

A direct consequence of excess continuum emission from accretion is the partial filling-in, or veiling, of photospheric absorption lines. By comparison with a spectral template of matching spectral type, the photospheric contribution can be estimated and removed, isolating the accretion-related excess spectrum \citep{Hartigan1991}. Modern determinations of mass accretion rates typically rely on joint UV–optical observations to constrain both the stellar and accretion components \citep[e.g.,][]{Ingleby2013, alcala_x-shooter_2014}, with nonaccreting PMS stars commonly adopted as templates due to their closer match in surface gravity and magnetic activity relative to main-sequence stars or theoretical spectra \citep{Valenti1993}. The extracted excess emission is reconstructed using accretion shock models and used to infer $\dot{M}$.

This methodology has been further refined through the introduction of multi-component accretion shock models, in which the accretion flow is represented by several columns spanning a range of energy fluxes, temperatures, and densities. In practice, these models typically employ low-, medium-, and high-energy density components to improve agreement with observed UV to blue-optical continua \citep{Ingleby2013}. While such models provide increased flexibility, they have also led to physically puzzling inferences. In particular, several studies report low-energy density (and correspondingly low-temperature, $T \approx 3000~\mathrm{K}$) accretion columns covering up to $\sim40\%$ of the stellar surface while contributing the majority of the inferred accretion luminosity \citep[e.g.,][]{Ingleby2013,pittman_towards_2022, pittman_odysseus_2025}.

At the same time, recent work has demonstrated that cool starspots covering large fractions of the stellar surface ($\gtrsim 50\%$) can strongly modify the UV–optical spectra of both nonaccreting \citep{PerezPaolino2024} and accreting PMS stars \citep{perez_paolino_starspots_2025}. Given the apparent ubiquity of spots covering large fractions of the surfaces of both classical and weak-lined T~Tauri stars, comparable biases are expected to affect accretion studies that rely on optical spectral types and WTTS photospheric templates, as suggested by \citet{Gangi}. In such cases, neither the unspotted photosphere nor the spotted surface is accurately represented, complicating the separation of stellar and accretion-related emission.

Are these  cool ($\sim$3000~K) columns covering up to 40\% of the stellar surface physical, or artifacts of stellar modeling assumptions? In this study, we analyze the sample of \citet[][\rev{hereafter} ODYSSEUS]{pittman_odysseus_2025} by using models of spotted accreting stars to \rev{explicitly model} the contribution from the stellar emission and determine the excess emission produced by the accretion shocks.

\section{UV-NIR Spectroscopic Data}\label{sec:data}
We use flux-calibrated UVB--VIS--NIR (3000--24{,}000~\AA) XSHOOTER ($R \sim 5600$--$18{,}400$) spectra for a large sample of T~Tauri stars\footnote{For a full description of the observations and data reduction process, we direct the readers to the aforementioned papers.}, which were obtained as part of the ESO PENELLOPE Large Program at the Very Large Telescope (VLT; Program ID 106.20Z8) and presented in \citet{pittman_odysseus_2025}.  We make use of the custom-reduced PENELLOPE data products described by \citet{Manara2021}, which are publicly available via Zenodo\footnote{\url{https://zenodo.org/communities/odysseus/}}, the ESO archive\footnote{\url{https://archive.eso.org/}}, and the ULLYSES High-Level Science Products collection\footnote{\url{https://archive.stsci.edu/prepds/ullyses/}}. Our reanalysis is performed directly on these reduced, flux-calibrated one-dimensional spectra.

We make use of ultraviolet and optical spectra obtained with the \textit{Hubble Space Telescope} as part of the ULLYSES Director’s Discretionary Time program \citet[GO16113, GO16114, GO16115; ][]{Roman-Duval2020}. Observations were acquired with the Space Telescope Imaging Spectrograph (STIS) and the Cosmic Origins Spectrograph (COS) using the G230L, G430L, and G750L gratings and combined to provide continuous wavelength coverage from $\sim$1700 to 10{,}000~\AA. The resulting spectra, obtained through the 52$\times$2 slit configuration and reduced within the ULLYSES High-Level Science Products pipeline, form the ultraviolet–optical basis of our spectral decomposition analysis. For this purpose, we merge the HST spectra with the X-Shooter spectra at 5500~\AA, and use the VIS-NIR arms of the X-Shooter data longward of this point. We note that the HST and X-Shooter data are scaled to match at the start of the VIS X-Shooter arm\rev{; the median scaling is 11\%, but it exceeds a factor of two for five stars (HD~104237~E, MY~Lup, RY~Lup, Sz~69, and XX~Cha). The \textit{HST}/STIS and X-Shooter spectra are not simultaneous. From the exposure times recorded in the ULLYSES high-level science products, the median separation between the STIS optical and X-Shooter exposures is 2.2~days (1.2~days excluding the archival cases below): 17 stars were observed within one day, 23 within 1--100 days, and for 11 stars (CS~Cha, CV~Cha, DE~Tau, DK~Tau~A, DM~Tau, DN~Tau, MY~Lup, RECX~11, RY~Lup, SSTc2d~J160830.7-382827, and Sz~68) the STIS spectra are archival and precede the X-Shooter spectra by 5--12~yr. Because CTTS vary on timescales of hours to days, we test the impact of this separation on our results in Section~\ref{sec:variability}.} 

\section{UV-NIR Models of Accreting Spotted Stars}
In this section we describe our two-step fitting framework for HST COS/STIS and X-Shooter spectra of accreting YSOs. We first fit spot-sensitive lines in the visual and near-infrared X-Shooter spectra to derive stellar atmospheric parameters (Section~\ref{sec:lines}). We then use these parameters to construct a two-temperature synthetic model of the stellar emission to which we add excess emission from an accretion shock and warm dust in the inner disk. Finally, we redden the combined stellar+excess model spectrum to fit the data (Section~\ref{sec:shock}). 

\subsection{Atmospheric Parameters from X-Shooter Line Fitting}\label{sec:lines}
The first stage of the pipeline uses a line-based fitting procedure to infer stellar atmospheric parameters from narrow wavelength windows in the visual and near-infrared X-Shooter spectra. These windows have previously been shown to provide robust constraints on the atmospheric properties of spotted stars \citep{PerezPaolino2025b} and rely on the presence of spot-sensitive atomic and molecular features \citep{PerezPaolino2024}. In the optical, key features include the Na\,\textsc{i} doublet near 0.59~\micron\ and prominent TiO molecular absorption bands around 0.7-0.8~\micron. In the near-infrared, important tracers include the blend of K, Mg, Ti, and Fe lines between 1.16–1.20~\micron, Mg and Fe features near 1.50~\micron, the K\,\textsc{i} line at 1.518~\micron, and the Si\,\textsc{i} doublet at 2.178~\micron. Additional temperature- and gravity-sensitive features include Ti and Si lines near 2.18~\micron, the Na\,\textsc{i} doublet at 2.20~\micron, and the CO overtone bandheads beyond 2.29~\micron\ \citep{rayner2009}.

We simultaneously fit for the spot filling factor ($f_{\rm spot}$), temperature of the unspotted photosphere ($T_{\rm phot}$), starspot temperature ($T_{\rm spot}$), surface gravity ($\log g$), projected rotational velocity ($v \sin i$), radial velocity ($v_r$), and a per-window veiling parameter ($r_i$) \footnote{The parameter $r_i$ has been observed to fluctuate substantially across wavelength \citep{Saad2025} so we allow it to vary across wavelength.} using a linear combination of photospheric and spotted components

\begin{equation}
\begin{split}
F_{\lambda,\rm model} =
F_{\lambda}(T_{\rm phot})(1 - f_{\rm spot}) +
F_{\lambda}(T_{\rm spot}) f_{\rm spot}
\end{split}
\end{equation}
\noindent
where the first term represents emission from the unspotted photosphere and the second term represents the contribution from cooler starspots. Veiling from excess continuum emission is modeled following \citet[e.g.,][]{Hartigan1991}

\begin{equation}
    F_\lambda^{\rm veil} = \frac{F_{\lambda}+r_{i}}{1+r_{i}}
\end{equation}

\noindent
where $F_{\lambda}$ is the intrinsic stellar flux, $F_\lambda^{\rm veil}$ is the observed veiled spectrum, and  $r_{i}=F_{\rm excess}/F_{continuum}$ is the veiling in each window. The parameter space is explored using the nested Bayesian sampler \textit{dynesty} \citep{DynestyZenodo, Speagle2020}, following the nested sampling formalism of \citet{Skilling2004, Skilling2006}. During fitting, we adopt flat, uninformative priors for all parameters and a Gaussian log-likelihood of the form

\begin{equation}
\ln p = -\frac{1}{2} \sum_n \left[
\frac{(y_{\mathrm{data}} - y_{\mathrm{model}})^2}{\sigma^2}
+ \ln \left( 2\pi \sigma^2 \right)
\right]
\end{equation}

To account for residual model imperfections, we additionally fit for a fractional model-uncertainty term, $k_{\rm unc}$, which is added in quadrature to the observational uncertainties to define an effective uncertainty \citep{Robinson2019},

\begin{equation}\label{eq:sigeff}
\sigma_{\mathrm{eff}} =
\sqrt{\sigma_{\mathrm{data}}^2 +
\left(y_{\mathrm{model}}k_{\mathrm{unc}}\right)^2}
\end{equation}

Typical values of $k_{\rm unc}$ are below 5\%, as this term primarily broadens the posterior distributions without significantly altering the best-fit parameters. Parameter uncertainties are reported as 1$\sigma$ intervals derived from the posterior distributions. 

Model spectra are drawn from the BT-Settl synthetic atmosphere grid \citep{allard2014}, spanning temperatures of 2000 to 7000~K, surface gravities of 2.5 to 5.0~dex, and rotational and radial velocities from 0 to 100~km~s$^{-1}$. The spot filling factor is allowed to vary between 0 and 1, corresponding to an unspotted surface and a fully spotted photosphere, respectively. Because models with interchanged photospheric and spot temperatures are physically degenerate, we impose the constraint $T_{\rm spot} \leq T_{\rm phot}$ throughout the fitting procedure.

\begin{figure*}
\centering
\includegraphics[width=1\linewidth]{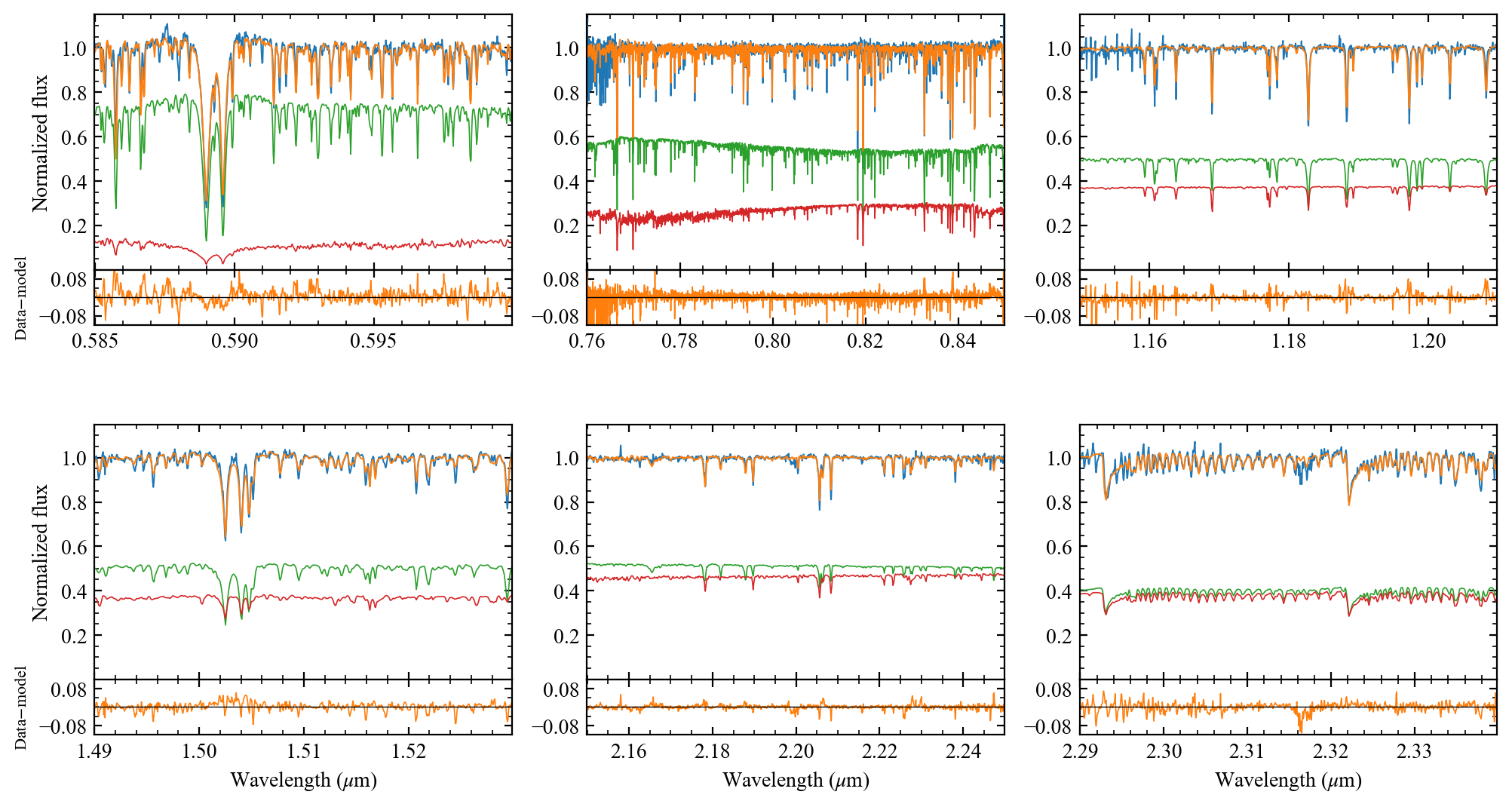}
\caption{\textbf{Line-window fits for the spotted-star atmospheric model.} 
Each panel shows one of the six regions used to constrain the stellar parameters. The RECX-11 data (blue) and the best-fit composite model (orange) are shown alongside the individual contributions from the unspotted photosphere (green) and the spots (red). \rev{The lower panels show the residuals (data$-$model) of the two-temperature fit (orange) and of a single-temperature fit to the same windows (purple).}} \label{fig:line_fit}
\end{figure*}

An example of these fits is shown in Figure~\ref{fig:line_fit} for RECX-11. The best-fit solution indicates that the spectrum is reproduced by a composite photosphere consisting of a component with $T_{\rm phot}=4548\pm11$\,K covering $37\pm1\%$ of the stellar surface and cooler spots with $T_{\rm spot}=3439\pm16$\,K covering the remaining $63\pm1\%$. The value of the model uncertainty term is modest with $k_{\rm unc}=2.2\%$, which is consistent with values found across the broader sample. Such uncertainties indicate that the models provide accurate representations of the line profiles within each of the adopted fitting windows\rev{; the residuals are shown in the lower panels of Figure~\ref{fig:line_fit}. A single-temperature fit to the same windows yields $T_{\rm eff}=4327$~K, $\log g=4.02$, larger veilings ($r_i=0.25$--$0.55$ versus $0.02$--$0.26$), a larger model-uncertainty term ($k_{\rm unc}=2.9\%$), and a Bayesian evidence lower by $\Delta\ln\mathcal{Z}=783$. The improvement in residual rms is modest (3--25\% per window, largest in the 2.15--2.25~\micron\ window), so the preference for the two-temperature model rests on the combination of features across all windows rather than on any single window}. All of the best-fit atmospheric parameters are presented in Table~\ref{tab:line}. It should be noted that while formal uncertainties are small ($\sim30$~K in some cases), systematic grid uncertainties from interpolation likely introduce systematic uncertainties of order $\sim50-75 K$ in fitted parameters which we do not account for in our analysis.

This methodology based on line shapes and strengths isolates the determination of atmospheric parameters from continuum-level effects that complicate broadband modeling. Because the fit is performed over narrow wavelength intervals, the inferred parameters are largely insensitive to interstellar extinction, which primarily modifies the large-scale spectral slope rather than local line morphologies. Consequently, the atmospheric parameters are constrained primarily by line depths and profiles rather than by the overall spectral energy distribution. This separation allows robust temperatures and surface gravities to be established before modeling the full UV-NIR spectral range where extinction and continuum excesses can significantly impact the shape of the spectra and model parameters.

For \rev{thirteen} stars (\rev{DE~Tau,} Hn~5, RECX 9, SSTc2d J161344.1\rev{-}373646, Sz~10, \rev{Sz~66, Sz~69,} Sz~103, Sz~97, Sz~99, V505~Ori, VZ~Cha, and WZ~Cha) the fitter returned an unspotted solution as the best-fit, which we classify as those solutions with $T_{phot}-T_{spot}$ discrepant with the empirical relationships shown in \citet{Herbst2020, PerezPaolino2025b} or $f_{spot}>90\%$. For these seemingly unspotted stars, we ran a single-component version of the line fitting routine, and present these values alongside the spotted stars in Table~\ref{tab:line}. We also note that 16 of the 67 stars in the ODYSSEUS sample were omitted from our analysis due either to a lack of X-Shooter data to allow for line-fitting or poor data quality that did not permit a reliable extraction of model parameters\rev{, leaving 51 stars, 38 with two-temperature and 13 with single-temperature solutions}.

\subsection{Broadband Modeling Including Accretion Shocks and Inner-Disk Emission}\label{sec:shock}
We model the emission from the accretion shock as an isothermal, plane-parallel hydrogen slab following \citet{Valenti1993, ManaraThesis}. The slab is parameterized by an energy flux, $\mathcal{F}$, a total particle density, $n$, and an effective thickness, $h$. The slab temperature is determined by the energy flux,
\begin{equation}
T_{\rm slab} = \left(\frac{\mathcal{F}}{\sigma_{\rm SB}}\right)^{1/4}
\end{equation}
where $\sigma_{\rm SB}$ is the Stefan--Boltzmann constant. 

The wavelength-dependent optical depth is constructed as the sum of hydrogen bound-free and free-free contributions together with H$^{-}$ bound-free and free-free opacity,
\begin{equation}
\tau_\lambda = \tau_\lambda^{\rm H} + \tau_\lambda^{\rm H^{-}}
\end{equation}
At optical and near-infrared wavelengths, the H$^{-}$ term becomes important; we adopt the analytic prescriptions of \citet{John1988} to evaluate its bound-free and free-free contributions. In practice, the H$^{-}$ opacity is computed as a function of wavelength and temperature and scaled by the local plasma properties through the product $n_e n_{\rm H}$.

Rather than fitting the slab thickness $h$ directly, we introduce a reference optical depth parameter, $\tau_{\rm ref}$, and rescale the raw optical-depth spectrum by a single multiplicative factor such that the total optical depth at a reference wavelength $\lambda_{\rm ref}$ matches the fitted value,
\begin{equation}
\tau_{\rm ref} \equiv \tau(\lambda_{\rm ref}) = 10^{\log\tau_{\rm ref}},
\qquad
\tau_\lambda = \tau_\lambda^{\rm raw}\,\frac{\tau_{\rm ref}}{\tau_{\lambda_{\rm ref}}^{\rm raw}}
\end{equation}
Throughout this work we adopt $\lambda_{\rm ref}=3000\,\text{\AA}$, near the Balmer continuum region. This normalization separates the wavelength dependence of the opacity from its absolute scale, allowing the overall optical depth to vary freely during fitting.
\begin{figure*}[!htb]
\centering
\includegraphics[width=1\linewidth]{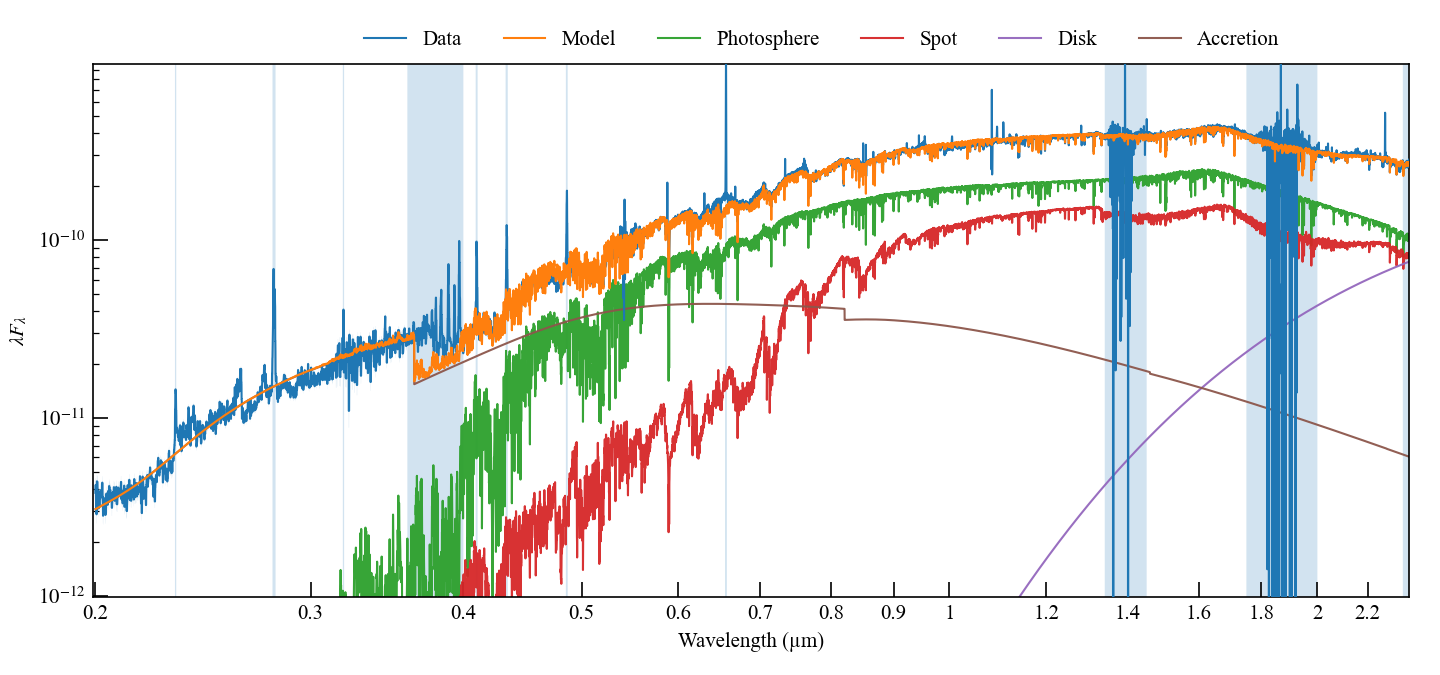}
\caption{\textbf{UV-NIR broadband fit for Sz 129.} The blue curve shows the flux-calibrated data, while the orange curve represents the total best-fit model. Individual model components are shown separately, with the photospheric contribution in green, cool-spot component in red, inner-disk blackbody emission in purple, and accretion-shock slab continuum in brown\rev{.} Shaded regions indicate wavelength intervals excluded in the fit due to strong telluric absorption, line contamination, or instrumental gaps. We additionally mask a narrow region near the \rev{Balmer} jump (0.36-0.4 \micron) as our slab model does not include emission lines as it contains only continuum opacity sources.} \label{fig:fit_acc}
\end{figure*}

Assuming LTE with source function $S_\lambda = B_\lambda(T_{\rm slab})$, the emergent slab flux is
\begin{equation}
F_\lambda^{\rm slab} = \left(1-e^{-\tau_\lambda}\right)\,B_\lambda(T_{\rm slab})
\end{equation}
which transitions between the optically thin regime, $F_\lambda^{\rm slab}\approx \tau_\lambda B_\lambda$, and the optically thick limit, $F_\lambda^{\rm slab}\rightarrow B_\lambda$. In this formulation, the slab contribution is governed by four parameters, $(\mathcal{F}, n, f_{\rm acc}, \log\tau_{\rm ref})$. The slab therefore provides a phenomenological description of the accretion continuum rather than a detailed physical shock-structure model like those of \citep{Robinson2019}.

The slab component is incorporated additively into the intrinsic stellar-plus-excess spectrum,
\begin{equation}
F_\lambda^{\rm int} = F_\lambda^{\rm surf} + f_{\rm disk} F_\lambda^{\rm disk} + f_{\rm acc} F_\lambda^{\rm slab}
\end{equation}
where $f_{\rm acc}$ is the filling factor of the accretion hotspot and sets the relative contribution of the accretion continuum and $f_{\rm disk}$ scales the inner-disk blackbody component. The slab and disk spectra represent the emergent flux per unit area, such that $f$ directly corresponds to the fractional stellar surface covered by emitting regions. 

The composite spectrum is subsequently reddened and scaled by $(R_\star/d)^2$ prior to fitting of the observed flux-calibrated spectrum using \textit{dynesty}. Together with $R_\star$, $A_V$, $T_{\rm disk}$, and $k_{unc}$ the slab parameters define the complete set of free parameters used to model the broadband UV-NIR spectra. Stellar atmospheric parameters are held fixed at values obtained from the narrow-region line analysis, such that the broadband fit primarily constrains the continuum excess components, extinction, and radius. Regions affected by strong telluric absorption or emission-line contamination are excluded from the likelihood evaluation.

We follow \citet{pittman_odysseus_2025} and use the \citet[CCM89; ][]{ccm89} extinction law for $\lambda > 3300$~\AA\, and for the ultraviolet ($100$--$3300$~\AA) use the \citet{Whittet2004} extinction law. To ensure continuity with the optical prescription, we renormalize the UV branch by a scalar factor such that $A_\lambda$ matches the CCM89 law. In all fits, $A_V$ is treated as a free parameter with uniform bounds, and we fix $R_V=3.1$ unless otherwise noted. 

Finally, we integrate the stellar contribution from each best-fit model between 10~nm and 100~\micron\ to compute the stellar luminosity, $L_\star$, which we decompose into photospheric and spot components ($L_{\rm phot}$ and $L_{\rm spot}$). This allows us to calculate the accretion and disk luminosities, $L_{\rm acc}$ and $L_{\rm disk}$, respectively. The dominant contribution to the bolometric luminosity uncertainty is the global flux-calibration scale, which we propagate as a multiplicative factor $\log_{10}(s)\sim\mathcal{N}(0,0.1)$. Because the fit absorbs an overall flux rescaling through the geometric normalization $A_{\rm scale}\propto (R_\star/d)^2$, we propagate this calibration term to scale our uncertainties. We chose 0.1~dex as a typical uncertainty scale as it is representative of X-shooter calibration systematics \citep[e.g.,][]{Claes2024}. Throughout, we use the distances and uncertainties reported in \citet{pittman_odysseus_2025}.

In Figure~\ref{fig:fit_acc} we present an example broadband UV--NIR fit for Sz~129. The observed flux-calibrated spectrum is reproduced by the combining the underlying synthetic spectrum of the spotted stellar photosphere with the warm dust disk and slab model accretion components, demonstrating that the model simultaneously captures the Balmer continuum, optical photospheric slope, and near-infrared excess within a single self-consistent framework. The best-fit solution corresponds to an accretion energy flux of $\log(\mathcal{F})=11.57\pm0.01$, implying a hotspot temperature of \rev{8975}~K covering \rev{$0.81\pm0.01\%$} of the stellar surface. The inferred stellar luminosity is $L_\star = \rev{0.532}\,L_{\odot}$, of which $0.183\,L_{\odot}$ arises from spotted regions, while the remaining $\rev{0.349}\,L_{\odot}$ arises from the unspotted photosphere. The accretion luminosity for this model is $\rev{0.150}\,L_{\odot}$ \rev{(Table~\ref{tab:acc})}.

\section{Photospheres, Starspots, and Accretion Shocks in Classical T Tauri Stars}
\subsection{Starspots on CTTS}\label{sec:spots}
Across the entire sample, we find starspots to be \rev{common. Of the 51 stars, 38 show} evidence of substantial starspot coverage, with a median spot filling factor of \rev{64\%} and a standard deviation of \rev{13\%}. The median spot-to-photosphere temperature ratio is \rev{$0.77\pm0.07$}, matching previous measurements for WTTS \citep{PerezPaolino2025b} and CTTS \citep{perez_paolino_starspots_2025}. Therefore, we find no substantial difference between the starspot morphologies of WTTS and CTTS. This suggests that the basic thermodynamic contrast of starspots is not strongly altered by ongoing accretion. Instead, the dominant effect of accretion appears to be the addition of continuum and emission components superimposed on an underlying spotted photosphere that resembles that of nonaccreting young stars. \rev{We caution that a two-component (spot plus photosphere) description is itself a simplification of the real surface temperature distribution, so these results constrain the average spot contrast and coverage rather than the spot morphology or its physical origin.}

We calculate spot-corrected effective temperatures following \citet{Gully2017} as

\begin{equation}\label{eq:spteff}
    T_{\rm eff}=[T_{\rm phot}^4(1-f_{\rm spot})+T_{\rm spot}^4f_{\rm spot}]^{0.25}
\end{equation}

\noindent and present them in Table~\ref{tab:line}. The effect of spots is to \rev{lower} effective temperatures on average by $\sim\rev{540}$~K with respect to the photospheric temperature\rev{, i.e., $T_{\rm eff}$ is cooler than $T_{\rm phot}$}. At fixed luminosity, a $\sim$500~K shift corresponds to a systematic radius offset on the order of tens of percent, which propagates into estimates of stellar luminosity and extinction. \rev{We test the resulting radii against rotation in Section~\ref{sec:rotation}.} The large inferred filling factors imply that substantial fractions of the stellar surfaces are magnetically active during the CTTS phase, consistent with the results of \citet{PerezPaolino2025separating}. 

Because continuum excess and emission features in CTTS spectra can in principle mimic cool photospheric components, we tested the stability of the inferred spot parameters against changes in continuum normalization and fitting windows. Although degeneracies exist between $T_{\rm phot}$, $T_{\rm spot}$, and $f_{\rm spot}$, the combination of temperature-sensitive features across the optical range strongly constrains the allowed parameter space, leading to well-defined posterior parameter distributions (see Figure~\ref{fig:corner_lines}).

These results indicate that starspots are a dominant component of the emergent spectra of CTTS and must be accounted for when deriving fundamental stellar parameters. In the following subsection, we examine how these spot-corrected temperatures alter inferred accretion properties.

\subsection{Shock Properties Inferred from UV-NIR Spectral Decomposition}\label{sec:shock_props}
\begin{figure*}
\centering
\includegraphics[width=1\linewidth]{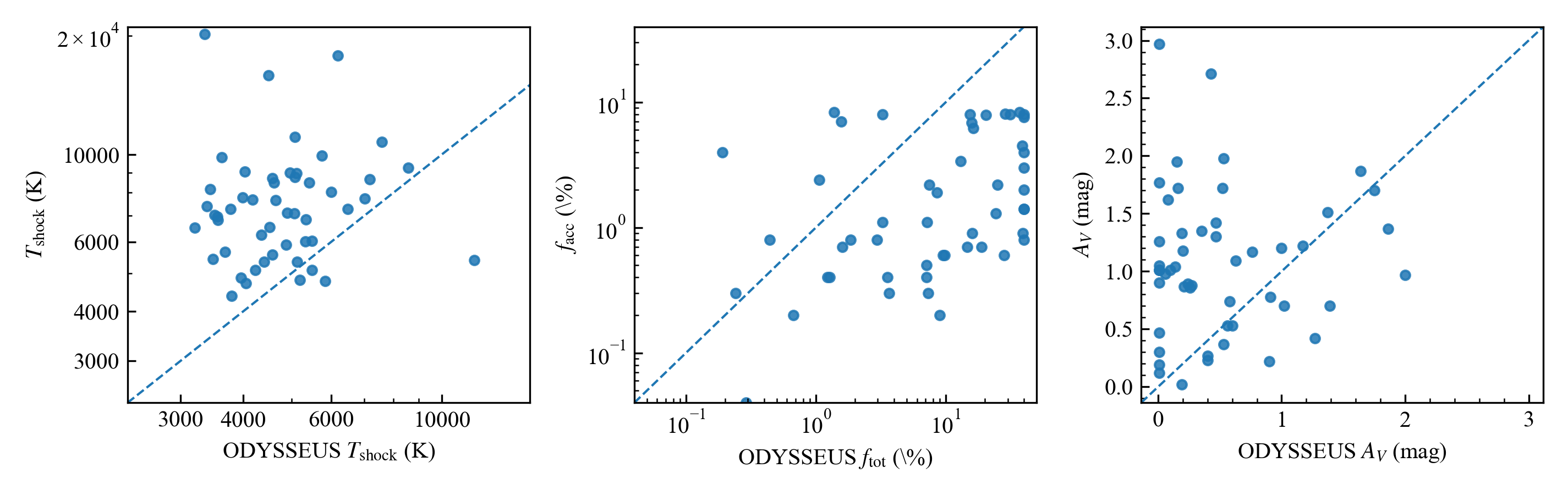}
\caption{
\textbf{Comparison between accretion and stellar parameters derived in this work and those reported by ODYSSEUS} \textit{Left:} Shock temperatures inferred from continuum modeling. Temperatures derived in this work are systematically higher, reflecting that cool starspots reproduce a significant fraction of the red and near-infrared continuum, removing the need for extended, low-temperature accretion solutions. \textit{Middle:} Accretion filling factors. Spotted models favor smaller hotspot covering fractions compared to ODYSSEUS. \textit{Right:} Visual extinction estimates. \rev{Our extinctions are higher than those of ODYSSEUS for 36 of the 51 stars (median $\Delta A_V=+0.46$~mag); see Sections~\ref{sec:shock_props} and \ref{sec:template} for a discussion of the origin of this offset.} \rev{Dashed lines show the one-to-one relation.}}\label{fig:comp}
\end{figure*}

The inclusion of starspots alters the values inferred for stellar and accretion luminosities, which in turn affects the inferred stellar radii, extinction values, and mass accretion rates. 
Since a substantial fraction of the NIR luminosity is attributed to cool starspots, the accretion component is no longer required to be as cool to reproduce the stellar spectrum, and the best-fit shock temperatures shift toward higher values. We find a median shock temperature of \rev{$T_{\rm shock}=7272$~K (16th--84th percentile range 5344--9062~K), compared to 4644~K (3624--6003~K) for the same stars in ODYSSEUS.} A star-to-star comparison is shown in the left panel of Figure~\ref{fig:comp}. These hotter temperatures are \rev{closer to} theoretical predictions and canonical assumptions \citep{Gullbring1998, DAlessio1998, Fischer2011}. At fixed filling factor, the radiative flux scales as $F \propto T^4$, implying a factor of $\sim 6$ increase from the median temperatures determined from ODYSSEUS to our spot-corrected models. However, we note that this is strongly dependent on the individual best-fit values. 
Along with an increase in the accretion temperature, we find a decrease in the filling factor of the accretion hotspot, with a median accretion filling factor \rev{$f_{\rm acc}=1.3\%$ (16th--84th percentile range 0.4--7.6\%). This is lower than the median for the same stars in the ODYSSEUS analysis (9.5\%; 1.3--39\%) by a factor of $\sim$7.} Importantly, the maximum \rev{$f_{\rm acc}$} we find is 8.3\% \rev{(CHX~18N and SSTc2d~J160830.7-382827)}, much lower than the solutions \rev{reaching the 40\% limit} in \citet{pittman_odysseus_2025} for several stars (Middle; Figure~\ref{fig:comp}). 

The increase in $T_{\rm shock}$ arises from a redistribution of luminosity contributions once starspots are explicitly modeled. In analyses that ignore starspots, the accretion component partially compensates for the red and NIR flux produced by cool surface regions, favoring cooler and spatially extended accretion solutions \citep[e.g.,][]{Ingleby2013}. When starspots account for this red-NIR emission, the accretion excess is instead constrained primarily by the blue and ultraviolet excess, leading to hotter and smaller-area shock solutions.

A comparison between the extinction values derived in this work and those from the ODYSSEUS analysis reveals systematic differences on a star-by-star basis (Right; Figure~\ref{fig:comp}). We find a median increase in the inferred extinction of $\Delta A_V = \rev{0.46}$~mag \rev{(16th--84th percentile range $-0.17$ to $+1.20$~mag)}. The largest discrepancy occurs for Sz~69, for which the extinction increases from $A_V = 0.01$ mag in ODYSSEUS to $A_V = 2.97$~mag in our analysis ($\Delta A_V = 2.96$~mag). 

\begin{figure*}
\centering
\includegraphics[width=1\linewidth]{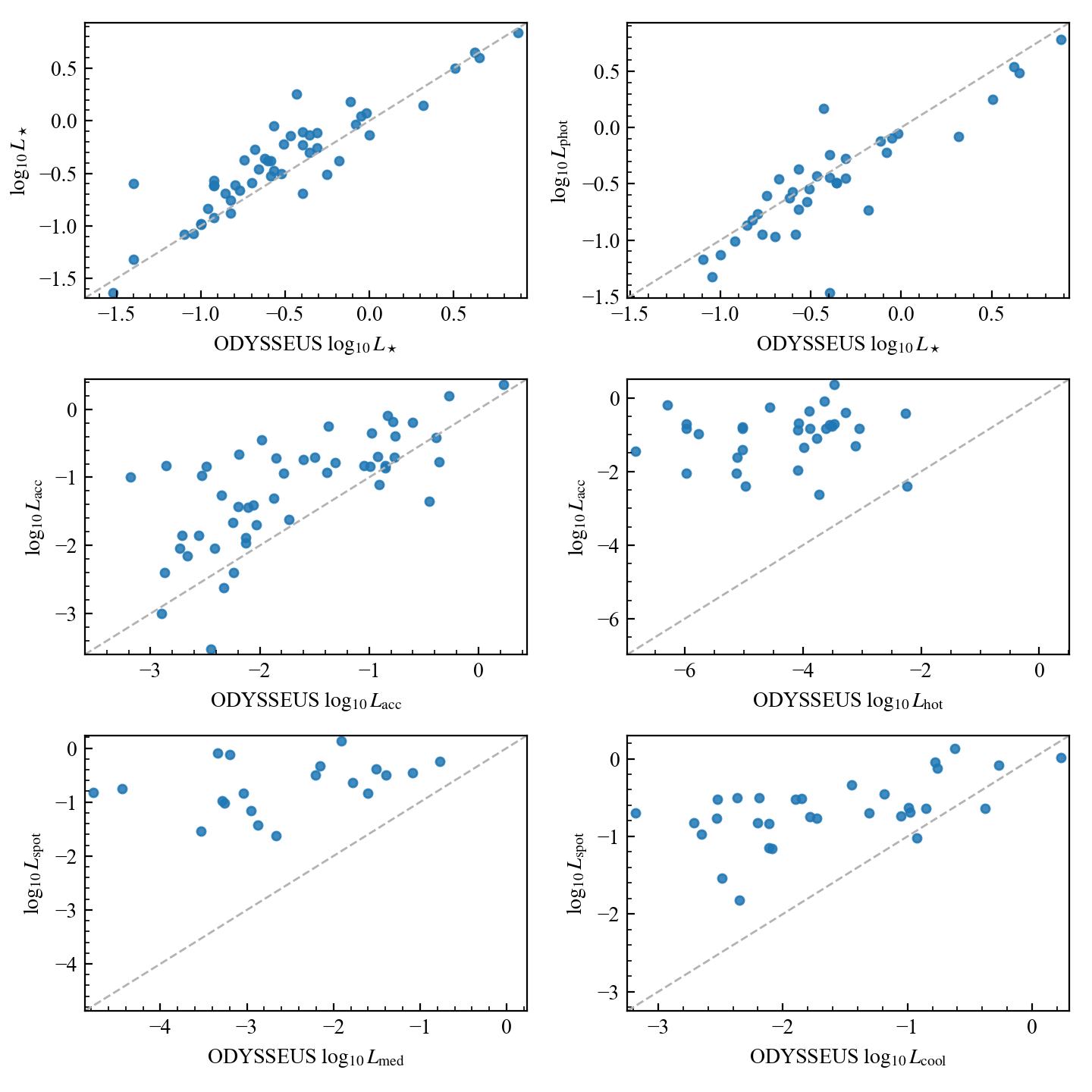}
\caption{
\textbf{Comparison between stellar and accretion luminosity components derived in this work and those reported by ODYSSEUS.}
\textit{Top left:} Stellar luminosities ($L_\star$) derived in this work compared to ODYSSEUS values.
\textit{Top right:} Photospheric luminosities ($L_{\rm phot}$) from spotted models compared against ODYSSEUS stellar luminosities. \textit{Middle left:} Total accretion luminosities ($L_{\rm acc}$). 
\textit{Middle right:} Accretion luminosities derived in this work compared to the high–energy accretion component ($L_{\rm high}$) inferred by ODYSSEUS.
\textit{Bottom left:} Spotted luminosity ($L_{\rm spot}$) compared to the intermediate-temperature accretion component ($L_{\rm med}$) from ODYSSEUS.
\textit{Bottom right:} Spotted luminosity compared to the cool accretion component used in ODYSSEUS.}\label{fig:large_comp}
\end{figure*}

These results propagate into accretion luminosity, where we find luminosities that are on average higher than ODYSSEUS, with a median \rev{0.47}~dex increase. When separating between spotted and unspotted stars, this offset decreases to \rev{0.17}~dex for unspotted stars but increases to \rev{0.54}~dex for spotted stars. ODYSSEUS employed WTTS templates that are themselves magnetically active and substantially spotted, as demonstrated in \citet{PerezPaolino2025b}. Consequently, the inferred discrepancy depends on the relative mismatch between the surface configuration of the template and target star. \rev{The shock temperatures do not follow the same trend: the median star-by-star difference is $+1940$~K for spotted stars and $+3680$~K for unspotted stars, so the hotter shock solutions are not confined to the spotted subsample.} \rev{The accretion-luminosity} behavior \rev{is consistent with} a picture in which continuum-fitting approaches that rely on spotted stellar templates partially conflate emission from the stellar photosphere with that of the accretion shock. Explicitly modeling the contribution from starspots \rev{reduces} this degeneracy, which allows the accretion excess to be constrained primarily by the ultraviolet continuum and, in turn, leads to \rev{hotter and more compact} shock solutions. This trend is shown in Figure~\ref{fig:large_comp} which displays a comparison between our inferred accretion luminosity and those from ODYSSEUS, as well as a comparison between the luminosities of different components. A comparison between the luminosities of the spot and photospheric component of the stellar luminosity and those of the medium and cool accretion components used in ODYSSEUS does not suggest that the missing accretion luminosity is accounted for entirely by starspots.

Instead, if a spotted WTTS template is used to model an unspotted or weakly spotted star, the redder template due to the presence of starspots leads to an incorrect representation of the stellar spectral energy distribution during photospheric subtraction. In this case, the stellar contribution at blue-UV wavelengths is underestimated, while the near-infrared continuum is correspondingly overestimated due to the excess red flux present in the spotted template \citep[See e.g., Figure~1 of][]{pittman_towards_2022}. This results in a redistribution of the accretion luminosity from bluer, higher energy density shocks, to colder, lower energy density shocks. As a consequence, the blue-UV accretion excess is underestimated, while the red-NIR excess is overestimated. When the template and target possess comparable spot properties, the continuum shapes are more closely matched and the magnitude of this bias is reduced. Nevertheless, even under these more favorable conditions, differences in spot filling factor, temperature contrast, and surface morphology prevent empirical WTTS templates from fully reproducing the intrinsic stellar spectrum, leaving substantial systematic uncertainties in the derived accretion luminosities \citep{perez_paolino_starspots_2025}. 

\subsection{Photospheric Template Mismatch and the Inferred Accretion Excess}\label{sec:template}

Our revised spectral decompositions favor hotter accretion components with smaller emitting areas than those inferred in the ODYSSEUS analysis. To examine one mechanism that could contribute to these differences, we construct a controlled experiment isolating the effect of photospheric template mismatch. Template subtraction is commonly used to separate stellar emission from the accretion continuum, with an optical veiling measurement setting the photospheric normalization \citep{Valenti1993, Hartigan1995, GHBC1998, Herczeg2008}. This normalization constrains the stellar contribution at the reference wavelength, but its extrapolation to other wavelengths depends on the spectral shape of the adopted template.

We construct a synthetic observation by adding an 8000~K slab spectrum to an unspotted 4000~K photosphere. The slab amplitude is chosen to impose an exact veiling of $r_0=1$ at $\lambda_0=0.52$~\micron, where
\begin{equation}
r_0 =
\frac{F_{\rm acc}(\lambda_0)}
     {F_\star(\lambda_0)}.
\end{equation}
No disk emission or extinction is included. We compare two photospheric templates: an exact copy of the input 4000~K photosphere, and a spotted spectrum composed of a 4600~K photosphere with 3400~K spots covering 70\% of the surface. The latter parameters are motivated by measurements of spotted WTTS spectra \citep{PerezPaolino2025b}. Both templates are scaled using the same imposed veiling and reference wavelength:
\begin{equation}
a =
\frac{F_{\rm obs}(\lambda_0)}
     {(1+r_0)F_{\rm temp}(\lambda_0)}.
\end{equation}
Thus, both scaled templates reproduce the true stellar flux at $\lambda_0$, and the experiment contains no uncertainty in the reference veiling.

\begin{figure}
\centering
\includegraphics[width=\linewidth]{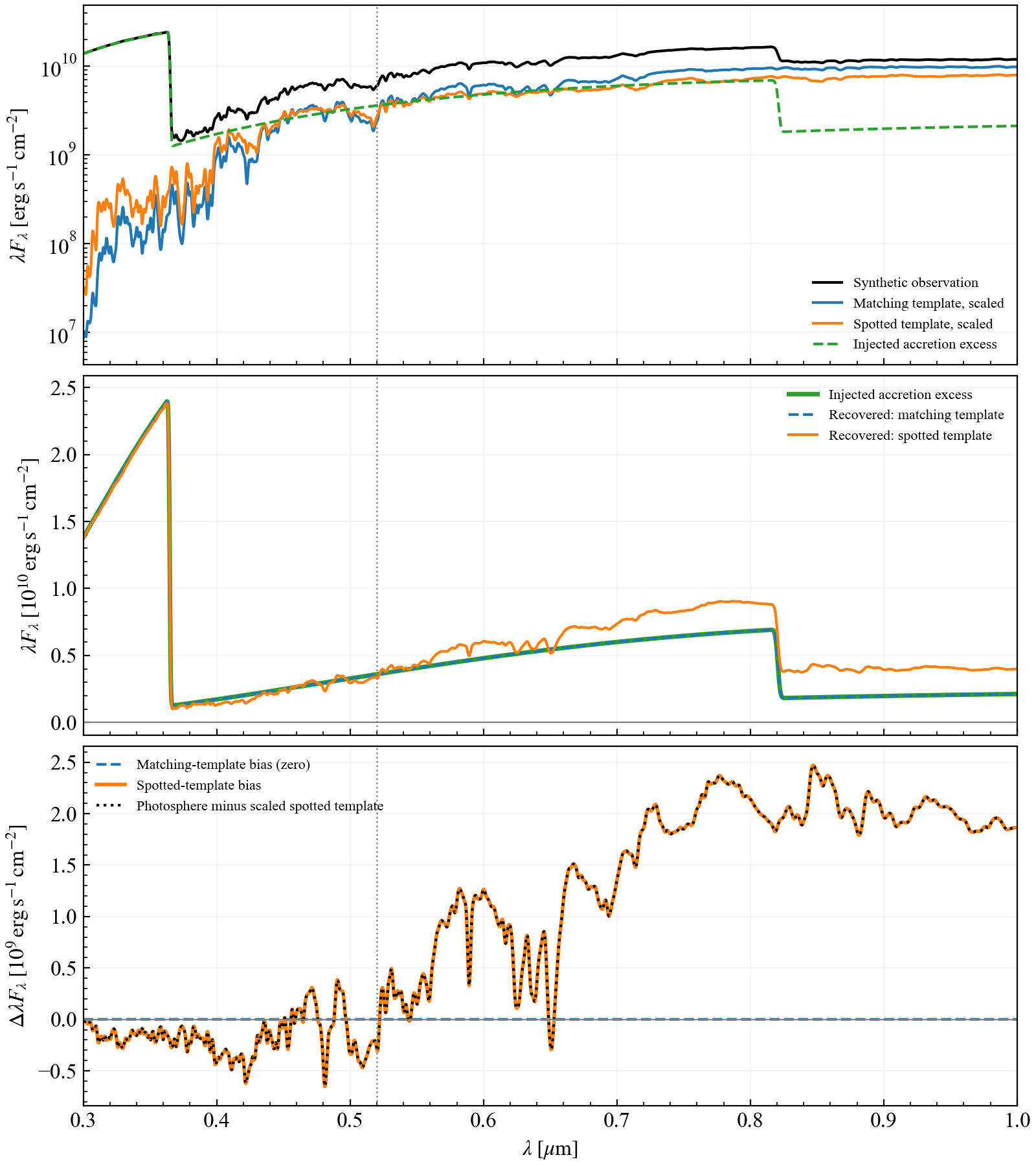}
\caption{
\textbf{Effect of photospheric template mismatch on the recovered accretion excess.}
Top: A synthetic observation containing a 4000~K photosphere and an 8000~K slab continuum, together with the injected excess and two scaled photospheric templates. The slab amplitude imposes $r_0=1$ at 0.52~\micron. The matching template reproduces the input photosphere; the spotted template combines a 4600~K photosphere with 3400~K spots covering 70\% of the surface. Both templates are anchored to the true stellar contribution at the reference wavelength.
Middle: Excess spectra recovered by subtracting each scaled template. The matching-template result overlaps the injected slab, while the spotted template introduces wavelength-dependent departures.
Bottom: Recovered excess minus injected excess. The spotted-template bias equals the difference between the true photosphere and the scaled spotted template. Spectra are smoothed identically for display; the reference wavelength is marked by a vertical dotted line.
}
\label{fig:sub_example}
\end{figure}

Subtracting the matching template recovers the injected slab spectrum (Figure~\ref{fig:sub_example}). A single reference veiling therefore provides sufficient normalization when the template reproduces the target's photospheric spectral shape. No assumption of wavelength-independent veiling is required: the reference measurement determines the template amplitude, while the template supplies the wavelength dependence of the stellar emission.

The spotted template, however, reproduces the stellar flux at the reference wavelength without reproducing its shape elsewhere. For the parameters adopted here, the spotted template underestimates the red stellar contribution, producing an artificial excess that increases the recovered accretion flux by approximately 30\% at 0.8~\micron\ and 91\% at 1~\micron. At shorter wavelengths, portions of the recovered excess are underestimated. The bias vanishes at the normalization wavelength by construction, but changes sign and amplitude elsewhere. Its detailed behavior depends on the template and target surface properties and on the chosen reference wavelength.

This experiment demonstrates that differences in photospheric shape can make an accretion excess appear redder even when the reference veiling is known exactly. In subsequent continuum fitting, the artificial red contribution could favor cooler accretion components with larger emitting areas. Template mismatch can also affect the inferred extinction, although the direction and magnitude of that shift depend on the relative spectral shapes and the constraints used in the broadband fit. These effects provide a possible contribution to the differences between our decompositions and those reported by \citet{pittman_odysseus_2025}; the experiment alone does not determine their contribution for individual stars.

Additional cool continuum components and mismatches between scaled templates and observed spectra have been reported in previous studies \citep{Fischer2011, McClure2013, Manara2014, ManaraThesis}. Our earlier analysis demonstrated that spotted templates can introduce artificial cool excesses in the near-infrared \citep{perez_paolino_starspots_2025}. The present experiment illustrates how the same photospheric mismatch can affect the optical continuum. Excluding wavelengths beyond 1~\micron\ does not necessarily remove this effect, because the mismatch can already be present within the optical fitting interval.

\section{Revised Stellar Parameters And Implications For Accretion Rates}
With stellar temperatures, luminosities, and surface gravities determined, we next derive stellar masses and ages. We then use these values to compute updated mass accretion rates.
\subsection{Masses and Ages}
\begin{figure}
\centering
\includegraphics[width=1\linewidth]{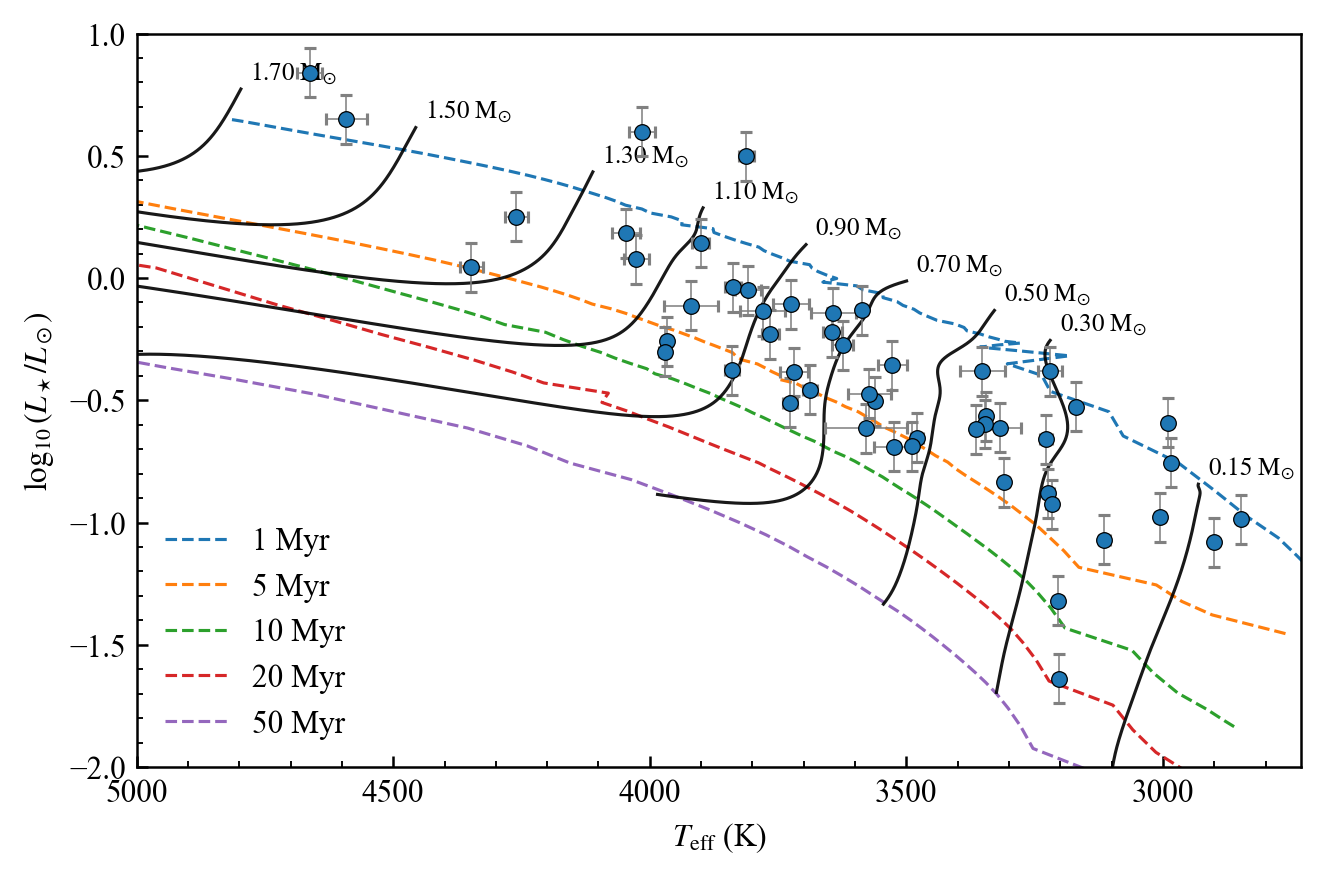}
\caption{\textbf{Hertzsprung–Russell diagram showing effective temperature versus stellar luminosity for the ODYSSEUS sample.} Overplotted are magnetic stellar evolution models from \citet{Feiden2012}, including isochrones at 1, 5, 10, 20, and 50 Myr (colored dashed curves) and evolutionary mass tracks spanning 0.15–1.7 M$_\odot$ (solid black curves).}
\label{fig:HRD}\end{figure}

An increasing number of studies have demonstrated that magnetic activity can significantly alter PMS stellar structure through the inhibition of convective energy transport \citep{Somers2015}. Evolutionary models incorporating these effects have therefore been developed, either through self-consistent coupling of magnetic fields to stellar structure calculations \citep{Feiden2012, Feiden2016} or through parameterized convection suppression produced by starspot coverage \citep{Somers2020}. Such models have been shown to reduce systematic biases in inferred stellar masses and ages \citep{PerezPaolino2024}, improve agreement with dynamical mass measurements \citep{Towner2025}, and mitigate the apparent age spreads observed in young star-forming regions \citep{Feiden2016}. Motivated by these improvements, we adopt the magnetic evolutionary models of \citet{Feiden2016} throughout our analysis. While gravity and temperature have been shown to be robust estimators of mass and age for young stars \citep{Connelley2026}, \citet{PerezPaolino2025separating} found that spectroscopic gravities in heavily spotted PMS stars are biased toward higher values due to line-formation depth effects in magnetically active regions. We therefore adopt mass and age estimates based on stellar luminosity and effective temperature measurements in this work. An HR diagram with target stars alongside these evolutionary models is shown in Figure~\ref{fig:HRD}. 

We note several important advantages of the present dataset that help mitigate common difficulties with inferring bolometric luminosities of young stars. The spectra used in this work are reliably flux calibrated through follow-up observations obtained with a $5\arcsec$ slit oriented along the parallactic angle, minimizing slit-losses and differential atmospheric extinction \citep{Manara2021}. Furthermore, the broad wavelength coverage provided by the combined X-Shooter and HST observations enables robust extinction estimates. Finally, explicitly accounting for starspots in the spectral modeling mitigates temperature and luminosity biases that commonly affect HRD-based analyses. 

Using the spot-corrected effective temperatures and stellar luminosities derived in the previous sections, we estimate stellar masses and ages through comparison with the magnetic evolutionary models of \citet{Feiden2016}. The bulk of our sample occupies the 1--10~Myr region of the HR diagram, with a median age of \rev{2.3}~Myr \rev{(16th--84th percentile range 1.4--5.7~Myr)}. Four stars lie well above the 1~Myr isochrone in a region ($\log(L_{\star}/L_{\odot}) > 0.4$) where the \citet{Feiden2016} models become unreliable \citep{flores_ishell_2024}. For these objects\rev{,} we therefore do not report masses or ages.

\begin{figure}
\centering
\includegraphics[width=1\linewidth]{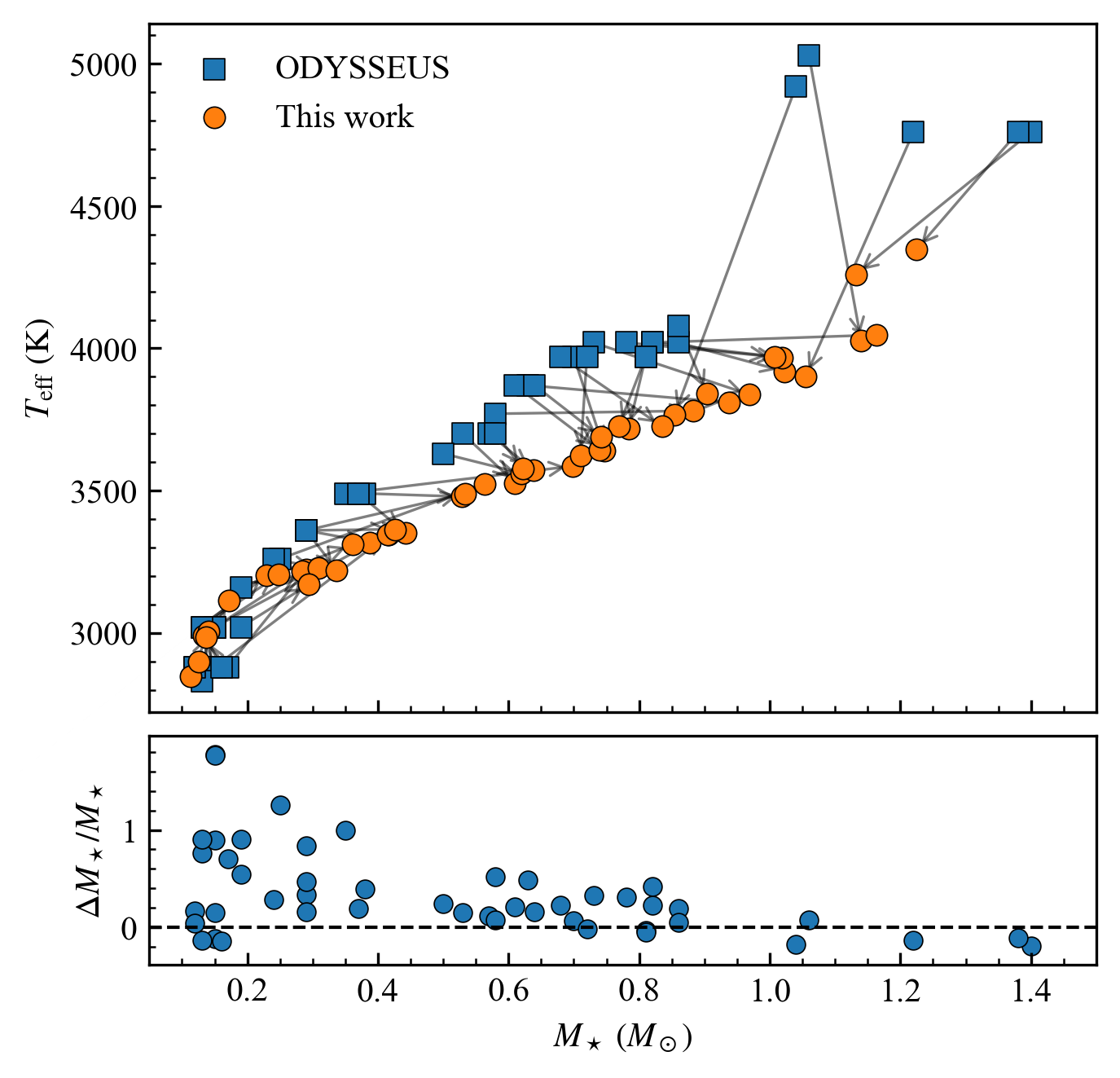}
\caption{\textbf{Comparison between stellar effective temperatures and masses derived in this work and those reported by ODYSSEUS for stars in common between both samples.} Arrows connect individual stars, pointing from the ODYSSEUS parameters to the values derived in this work, illustrating systematic shifts introduced by revised stellar properties. Differences primarily reflect changes in inferred effective temperature and mass arising from the inclusion of starspot effects in the stellar characterization. The bottom plot shows fractional mass residuals, with our masses generally higher between $0.2-1.0\,M_{\odot}$}
\label{fig:T_M}\end{figure}

In Figure~\ref{fig:T_M} we compare the effective temperatures and stellar masses derived in this work with those adopted by \citet{pittman_odysseus_2025}. We find systematic differences among $0.3$--$1.0\,M_{\odot}$ stars, for which spot-corrected temperatures are cooler by several hundred Kelvin at fixed mass. These shifts are consistent with previous results showing that magnetic activity and starspot coverage modify the apparent photospheric properties of PMS stars \citep{PerezPaolino2025b}. Magnetic inhibition of convection produces cooler effective temperatures for stars at fixed mass and age, thereby altering HR-diagram placement. These revised stellar parameters propagate directly into inferred accretion rates discussed in the following section.

\subsection{Mass Accretion Rates}
The mass accretion rate is related to the accretion luminosity by 
\begin{equation}\label{eq:mdot}
\dot{M}=\frac{L_{\rm acc} R_\star}
{G M_\star}  \left(1 - \frac{R_\star}{R_{\rm in}}\right)^{-1}
\end{equation}
\noindent where $R_{\rm in}$ is the disk truncation radius, typically assumed to be $R_{\rm in} \approx 5R_\star$ for magnetospheric accretion and which we adopt in this study.

The inferred mass accretion rate is therefore directly affected by the estimated stellar radius, mass, and accretion luminosity, all of which we have found to be affected by starspots. Consequently, revisions to stellar parameters propagate nonlinearly into inferred accretion rates, altering both the normalization and slope of empirical $\dot{M}$--$M_\star$ relations. We therefore recompute mass accretion rates using our derived stellar parameters.

\begin{figure}
\centering
\includegraphics[width=1\linewidth]{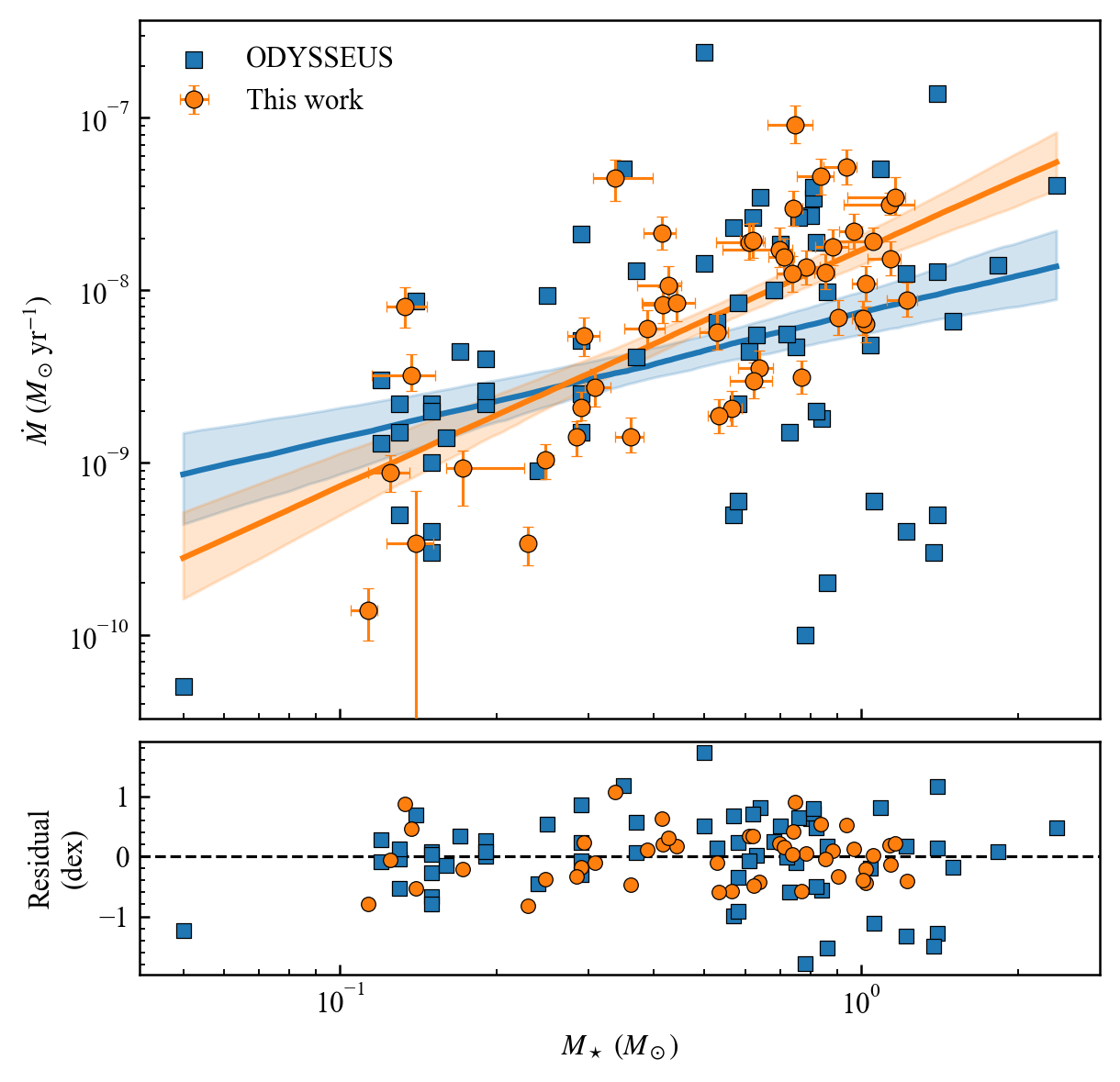}
\caption{\textbf{Mass accretion rate as a function of stellar mass.} Circles with error bars show results from this work, where stellar masses are derived from the \citet{Feiden2016} evolutionary models using spot-corrected effective temperatures and luminosities. Squares show values reported by the ODYSSEUS survey. Solid and dashed lines indicate power–law fits of the form $\dot{M} \propto M_\star^{\alpha}$ to the samples. While both datasets recover a positive correlation between stellar mass and accretion rate, systematic differences in slope and normalization highlight the impact of stellar and accretion modeling assumptions on inferred accretion scaling relations. The bottom panel shows residuals around the best-fit line.}
\label{fig:MdotMstar}\end{figure}

A comparison between our inferred mass accretion rates and those of \citet{pittman_odysseus_2025} is shown in Figure~\ref{fig:MdotMstar} in the $\dot{M}(M_{\star})$ plane. We find systematically higher mass accretion rates, with a median offset of $\Delta\log \dot{M} = \rev{0.35}$~dex (16--84\%: \rev{$-0.47$ to 0.96}~dex) relative to \citet{pittman_odysseus_2025}. However, the distribution exhibits substantial star-to-star shifts, reflecting object-dependent revisions to stellar parameters. This results in a steeper $\dot{M}\propto M_{\star}^\alpha$ power law, increasing from $\alpha~\sim0.73$ \rev{for the full ODYSSEUS sample (67 stars; $\alpha\sim0.33$ for the 47 stars in common)} to $\alpha \sim1.47$ in this work. We emphasize that this effect is not caused solely by our choice of $R_{in}=5R_{\star}$, as changing this parameter would just shift all of the mass accretion rates by $\sim$0.1 dex, much less than the observed $\sim$0.36~dex systematic increase, and it would not change the slope of the $\dot{M}- M_{\star}$ relationship.

In Figure~\ref{fig:T_M}, stars in the $0.2$--$0.9\,M_\odot$ mass range systematically shift toward higher inferred masses, in some cases by up to a factor of two, while stars above $\sim1\,M_\odot$ tend to decrease in mass by up to $\sim20\%$. These mass revisions redistribute stars along the mass axis. At the same time, the inferred accretion rates increase in a mass-dependent manner, with larger upward revisions at higher mass. These high-mass stars also increased in luminosity due to differences in our inferred $L_{acc}$ and $A_V$. The combined effect steepens the empirical $\dot{M}$--$M_\star$ relation, notably eliminating the population of apparently high-mass, weakly accreting stars present in the ODYSSEUS analysis. 

In addition to modifying the slope, the spot-corrected stellar parameters reduce the dispersion about the best-fitting relation. Using ordinary least-squares, the median absolute deviation (MAD) of $\log \dot{M}$ about the fitted $\dot{M}$–$M_\star$ relation \rev{is $0.43$~dex for the full ODYSSEUS sample, $0.39$~dex for the ODYSSEUS values of the 47 stars in common, and $0.32$~dex in this work. The contrast is larger in the $0.5$--$1.1\,M_\odot$ mass range, where the MAD is $0.50$~dex for ODYSSEUS and $0.35$~dex in our analysis.}

To assess whether this reduction depends on the adopted regression methodology, we additionally performed a hierarchical Bayesian fit that explicitly incorporates measurement uncertainties and intrinsic scatter. The inferred slopes remain consistent with those obtained from the ordinary least-squares regression, yielding \rev{$\dot{M} \propto M_\star^{1.37\pm0.23}$} for this work compared to \rev{$\dot{M} \propto M_\star^{0.84\pm0.24}$} for \rev{the full} ODYSSEUS \rev{sample}. Crucially, the hierarchical model confirms a substantial reduction in intrinsic dispersion: the inferred intrinsic scatter decreases from $\sigma_{\rm int}=\rev{0.70^{+0.07}_{-0.06}}$~dex in ODYSSEUS to $\rev{0.44^{+0.05}_{-0.04}}$~dex in the spot-corrected analysis. \rev{Restricting both samples to the 46 stars in common, $\sigma_{\rm int}$ decreases from $0.65^{+0.08}_{-0.07}$~dex to $0.44\pm0.05$~dex (posterior probability 0.99 that it is smaller). This result does not change when the measurement uncertainties are propagated ($0.65\to0.43$~dex) or when the slopes and intercepts of the two samples are fit independently rather than with a shared hyperprior. Fitting the two samples independently gives a shallower ODYSSEUS slope for these stars ($0.34\pm0.29$, versus $0.50\pm0.30$ with the shared hyperprior).} While accretion variability undoubtedly contributes to the remaining scatter, these results indicate that uncertainties in stellar characterization constitute a comparably important, and previously unquantified, and underappreciated source of variance in empirical accretion scaling relations.

\section{Discussion}
The results presented here suggest that the presence of starspots affects inferences of every stellar parameter. Physically, smaller inferred hotspot covering fractions and hotter continuum components are \rev{closer to the} compact magnetospheric accretion columns predicted by theory \citep{Hartmann1994, Calvet1998} and with spatial constraints from interferometry in nearby systems \citep[e.g.,][]{gravity_collaboration_measure_2020}. \rev{This agreement does not by itself establish which decomposition is closer to reality, because both rely on simplified descriptions of the stellar surface and of the shock.} Observationally, systematic increases in $A_V$ and $L_{\rm acc}$ would affect HR diagram placement, inferred disk dispersal timescales, and comparisons of accretion rates across star-forming regions. More broadly, if starspot-induced continuum differences contribute to the canonical scatter in the $\dot{M}$--$M_\star$ relation, then disentangling magnetic surface structure from accretion diagnostics becomes essential for isolating the truly stochastic component of disk accretion. Homogeneous evolutionary models of spotted stars will be required to place accretion physics, disk evolution, and stellar magnetic evolution on a consistent empirical footing.

\subsection{\rev{Rotational Check of the Stellar Radii}}\label{sec:rotation}
\rev{The spot-corrected effective temperatures are $\sim$540~K cooler than the photospheric temperatures on average (Section~\ref{sec:spots}), which at fixed luminosity changes the inferred radii by tens of percent. Rotation provides a test of these radii that is independent of $T_{\rm eff}$, $L_\star$, and extinction. For a star with a photometric rotation period $P$ and a projected rotational velocity $v\sin i$, the projected radius is $R\sin i=P\,v\sin i/2\pi$. For an isotropic distribution of spin axes $\langle\sin i\rangle=\pi/4\approx0.785$, and a set of radii that is systematically too large (too small) yields $\langle\sin i\rangle$ below (above) this value \citep{Rhode2001}.}

\rev{We adopted TESS periods from \citet{Pittman2025rot}, which were measured for this sample (41 of 43 stars), supplemented by \citet{Donati2012} for Sz~75 (GQ~Lup) and \citet{Kounkel2022} for CHX~18N. We adopted $v\sin i$ only from spectrographs with $R\gtrsim30{,}000$: \citet{Nguyen2012}, \citet{Manara2021}, \citet{White2007}, \citet{Torres2006}, \citet{Jayawardhana2006}, \citet{Gunther2010}, \citet{Donati2012}, \citet{ZunigaFernandez2021}, and \citet{Alqubelat2026}. Our X-Shooter $v\sin i$ values were not used, because most are unresolved (Table~\ref{tab:line}). Of the 51 stars, 27 have both measurements. Most Lupus members lack published high-resolution $v\sin i$ and are therefore not included.}

\rev{Comparing $R\sin i$ with the stellar radii, our broadband-fit radii give $\langle\sin i\rangle=0.74\pm0.06$ (bootstrap uncertainty), and radii computed from $L_\star$ and the spot-corrected $T_{\rm eff}$ give $0.75\pm0.06$. Both are consistent with $\pi/4$: in Monte Carlo realizations of isotropic inclinations that include the $v\sin i$ uncertainties, offsets at least as large occur in 28\% and 39\% of trials, respectively. The ODYSSEUS radii give $\langle\sin i\rangle=0.98\pm0.11$, with 11 of the 27 stars at $\sin i>1$; such an offset never occurred in 2000 isotropic realizations. Reconciling the ODYSSEUS radii with the rotation data would require radii $\sim$25\% larger, equivalent to effective temperatures $\sim$400~K cooler at fixed luminosity. These conclusions hold when we exclude stars with ambiguous, low-confidence, or blended periods (CHX~18N, CVSO~58, CVSO~146, CVSO~176, HD~104237~E, Hn~5, Sz~84, Sz~110, and Sz~129) and known multiple systems (CS~Cha, DK~Tau~A, RECX~9, Sz~19, and Sz~68). For the remaining 17 stars, $\langle\sin i\rangle=0.73\pm0.07$ for our radii and $0.99\pm0.14$ for the ODYSSEUS radii. For the spotted stars alone (22 stars), $\langle\sin i\rangle$ is 0.70 for our radii and 1.00 for the ODYSSEUS radii. For the five unspotted stars, the two sets of radii give similar values (0.88--0.89). Stars with detected periods may be biased toward high inclinations, which would raise the expected $\langle\sin i\rangle$ above $\pi/4$. This bias would strengthen the tension with the ODYSSEUS radii and slightly increase it for ours.}

\subsection{Intrinsic Variability versus Stellar-parameter Bias?}\label{sec:variability}
The large dispersion in the empirical $\dot{M}$--$M_\star$ relation has traditionally been attributed to stochastic accretion variability, rotational modulation of hotspots, and secular evolution of disk accretion rates \citep{costigan_temperaments_2014}. Indeed, classical T Tauri stars exhibit variability across a wide range of timescales, from rotational modulation on days to structural disk changes over months or years \citep{venuti_mapping_2014}, which has been invoked as the dominant source of the canonical $\sim 1$ dex scatter at fixed mass \citep{Natta2006}. However, multiepoch studies find typical accretion variability amplitudes of $\sim$0.3–0.6 dex, smaller than the full population-level dispersion in the $\dot{M}–M_\star$ relation, suggesting that variability alone cannot account for the observed spread \citep{costigan_lamp_2012, costigan_temperaments_2014}.

Our results suggest that variability, while important, does not constitute the sole contributor to the observed dispersion. When stellar parameters are revised to account explicitly for starspots, both the slope and the intrinsic scatter of the $\dot{M}$--$M_\star$ relation change in a systematic way. In particular, the hierarchical modeling indicates a reduction in the inferred intrinsic dispersion from $\sigma_{\rm int} \approx \rev{0.65}$~dex to $\approx \rev{0.44}$~dex \rev{for the stars in common (0.70 to 0.44~dex relative to the full ODYSSEUS sample)}. This shift cannot be attributed to variability alone, since the underlying observational data are the same. Instead, it indicates that a non-negligible fraction of the previously inferred dispersion was introduced by inconsistencies in stellar characterization. These results are in line with the findings of \citet{Gangi}, who found a reduction in the scatter of the $\dot{M}-M_{\star}$ relation when accounting for starspots for deriving stellar parameters.

Conceptually, variability and stellar parameters affect the accretion relation in different ways. Intrinsic variability primarily introduces vertical scatter in $\dot{M}$ for individual stars, reflecting temporal changes in accretion luminosity at fixed stellar mass. By contrast, systematic biases in $T_{\rm eff}$, $A_V$, $R_\star$, and the partitioning of continuum components can shift stars in both $\dot{M}$ and $M_\star$. Because these shifts are often correlated with spectral type and spot properties, they can reshape not only the normalization but also the slope and dispersion of the population-level relation. In that sense, stellar parameter bias is not simply an additive noise term but a structured distortion that can masquerade as intrinsic physical scatter.

\rev{The temporal offset between the \textit{HST} and X-Shooter observations (Section~\ref{sec:data}) provides an additional layer of complexity. On timescales of days, both accretion luminosity and visible starspot distributions can change due to rotational modulation or short-term variability \citep[e.g.,][]{Kulkarni2013}. Variability alone cannot explain the systematic trend toward hotter, smaller-area shock solutions, because we use the same \textit{HST} data as ODYSSEUS. To test whether non-simultaneity affects our results, we compared the 17 stars whose STIS optical and X-Shooter spectra were obtained within one day with the remaining stars. Once the two spectra are matched at 0.55~\micron, the change in the Balmer-continuum color $F_{0.345}/F_{0.55}$ between the two epochs is smaller for the near-simultaneous subset (median 0.08~dex) than for the 1--100~day (0.11~dex) and archival (0.11~dex) subsets, and it correlates weakly with the time separation (Spearman $\rho=0.29$, $p=0.04$). The differences from ODYSSEUS are nevertheless present in the near-simultaneous subset: median $\Delta\log L_{\rm acc}=+0.33$~dex, $\Delta T_{\rm shock}=+3020$~K, $\Delta\log f_{\rm acc}=-1.06$~dex, and $\Delta A_V=+0.41$~mag, compared with $+0.60$~dex, $+2030$~K, $-0.57$~dex, and $+0.60$~mag for the stars with longer separations (two-sided Mann--Whitney $p=0.12$, 0.41, 0.05, and 0.97). The $\dot{M}$--$M_\star$ slope of the near-simultaneous subset, $\alpha=1.71\pm0.41$ (16 stars), is consistent with that of the full sample and steeper than the ODYSSEUS slope for the same stars ($0.78\pm0.34$). The reduction in scatter, however, is not reproduced in this small subset (MAD 0.33~dex in this work versus 0.18~dex for ODYSSEUS), so the scatter comparison should be regarded as less robust than the change in slope. For the 11 stars with archival STIS spectra, the shock temperatures agree with ODYSSEUS (median $\Delta T_{\rm shock}=+210$~K), and their results should be treated with caution.} 

\subsection{Consequences for Population Studies}
If starspot-aware spectral modeling systematically revises $A_V$, $L_{\rm acc}$, and $\dot{M}$ upward while steepening the $\dot{M}$--$M_\star$ relation, several population-level inferences may require reassessment. Disk lifetimes are often inferred from the fraction of accreting stars as a function of cluster age and from the decay of median $\dot{M}(t)$ \citep[e.g.,][]{Fedele2010}. If accretion rates have been systematically underestimated, particularly in a mass-dependent manner, then the normalization and slope of the empirical $\dot{M}(t)$ relation shifts. This affects estimates of viscous timescales and disk dispersal efficiencies, and forces modified interpretations of how rapidly disks evolve in different mass regimes.

Revised accretion rates also impact stellar growth histories. Because the total mass accumulated during the CTTS phase depends on the time integral of $\dot{M}$, even modest systematic offsets can alter inferred stellar growth fractions \citep{Hartmann90_optical_veiling}. A steeper $\dot{M}$--$M_\star$ scaling implies that higher-mass PMS stars may process disk material more rapidly, potentially shortening the effective window for giant planet formation around such stars, while lower-mass stars sustain comparatively prolonged accretion. This mass dependence propagates into planet formation timelines, influencing migration histories and the efficiency of core and envelope assembly \citep{Alexander2014}. 

\section{Conclusion}
In this study, we revisited UV--NIR accretion modeling of classical T~Tauri stars in the ODYSSEUS sample using a self-consistent spectral decomposition that explicitly includes starspots alongside accretion shocks and warm inner-disk emission. Relative to spot-free analyses, the best-fit accretion solutions shift toward hotter, more compact accretion hotspots, while eliminating the need for spatially extended, low-energy-density columns with large filling factors \citep[e.g.,][]{Ingleby2013,pittman_towards_2022,pittman_odysseus_2025}. This result is similar to our previous finding that the intermediate-temperature excess proposed by \citet{Fischer2011} could be eliminated through the introduction of a \rev{starspot} component \citep{perez_paolino_starspots_2025}. Here we find a median shock temperature of \rev{$T_{\rm shock}=7272$~K (16th--84th percentile range 5344--9062~K)} and a median hotspot covering fraction of \rev{$f_{\rm acc}=1.3\%$ (0.4--7.6\%)}, values that are \rev{closer to} canonical expectations for magnetospheric accretion shocks \citep{Gullbring1998,Calvet1998}. 

A key methodological outcome is that single-wavelength template scaling, particularly when using magnetically active WTTS templates, can imprint a wavelength-dependent continuum mismatch that redistributes inferred accretion luminosity from the ultraviolet into apparently cooler and larger-area excess components. This provides a natural explanation for the ubiquity of ``cool, large-area'' accretion continua reported in UV--optical studies and highlights that these components can be produced by template mismatch rather than by genuinely low-energy-density accretion columns. The same mechanism also biases extinction estimates because spotted templates are intrinsically redder than unspotted templates. This leads to underestimates of $A_V$ when template redness modifies the best-fit interstellar reddening, which then propagates into underestimated accretion luminosities. Consistent with this picture, we find substantial star-by-star extinction revisions, with a median increase of $\Delta A_V=\rev{0.46}$~mag (but as large as \rev{2--3~magnitudes for Sz~69 and Hn~5}) relative to ODYSSEUS. We also find systematically larger accretion luminosities, with a median increase of \rev{0.47}~dex relative to the ODYSSEUS values.

Using spot-corrected stellar parameters and accretion luminosities, we infer systematically higher mass accretion rates and recover a steeper empirical scaling, with $\dot{M}\propto M_\star^{1.47}$ (OLS; $\alpha\simeq\rev{1.37}$ under hierarchical regression), compared to the shallower relation obtained in ODYSSEUS. Importantly, hierarchical modeling indicates that the inferred intrinsic dispersion decreases from $\sigma_{\rm int}\approx\rev{0.65}$~dex to $\approx\rev{0.44}$~dex \rev{for the stars in common}, implying that a significant fraction of the canonical scatter in the $\dot{M}$--$M_\star$ relation can arise from structured stellar-parameter and continuum-decomposition biases rather than from stochastic accretion variability alone \citep{costigan_lamp_2012,costigan_temperaments_2014}. This result motivates a reassessment of population studies that rely on accretion-rate distributions, including disk lifetime estimates and the inferred decay of accretion with age \citep[e.g.,][]{Fedele2010,Alexander2014}. If accretion rates have been systematically underestimated in a mass-dependent way, then the normalization and slope of empirical accretion evolution relations, and the implied timescales for disk dispersal and planet formation, may require revision.

More broadly, our findings emphasize that starspots are not a secondary complication but a primary component of the emergent spectra of accreting young stars, and that robust accretion estimates require spot-aware modeling across wide wavelength baselines. The ODYSSEUS dataset is particularly well-suited for this because it combines reliable flux calibration with UV--NIR coverage, enabling extinction, photospheric structure, and continuum excesses to be constrained simultaneously. Future progress will benefit from (i) spot-aware template frameworks in accretion decompositions, (ii) simultaneous UV--NIR observations that reduce ambiguities from short-term variability, and (iii) tests against independent constraints on stellar parameters, such as dynamical masses\rev{,} interferometric radius measurements\rev{, and rotational radii (Section~\ref{sec:rotation})}. 

\begin{acknowledgements}
This work makes use of observations obtained at the European Southern Observatory under Program 106.20Z8 and archival data retrieved from the ESO Science Archive Facility \rev{\citep{PENELLOPE_ESO_DOI}}, including Program IDs 090.C-0050(A), 093.C-0658(A), 094.C-0805(A), and 108.22M8.001.

This research also uses data acquired with the NASA/ESA \textit{Hubble Space Telescope} and accessed through the Mikulski Archive for Space Telescopes (MAST). STScI is operated by AURA, Inc., under NASA contract NAS 5-26555. The ULLYSES high-level science products utilized here are available via MAST \rev{\citep{ULLYSES_MAST_DOI}; see also \citet{Roman-Duval2020}}.

\facilities{{HST (STIS)}, {HST (COS)}, {VLT (X-Shooter)}}

\software{{Astropy \citep{AstropyI, AstropyII, AstropyIII}}, Spextool \citep{cushing2004}, matplotlib \citep{Hunter2007}, Scipy 
\citep{jones2014}, Numpy \citep{VanderWalt2011}, emcee \citep{Foreman-Mackey2013}, SpectRes \citep{2017arXiv170505165C}}

\end{acknowledgements}

\FloatBarrier
\pagebreak

\restartappendixnumbering
\appendix
\section{Sensitivity of Broadband Fits to $R_V$ Choice}
We further quantified the sensitivity of the solutions by refitting a representative sample of ten stars using $R_V=5.0$ instead of the adopted $R_V=3.1$. Here we report the parameter shifts as fractional differences, $(\mathrm{before}-\mathrm{after})/\mathrm{before}$. The median fractional changes are modest: $\Delta R / R = 0.01\%$, $\Delta A_V / A_V = -8.33\%$, corresponding to shifts of 0.1-0.2 mags, $\Delta f_{\rm acc} / f_{\rm acc} = 8.51\%$, $\Delta L_\star / L_\star = 0.01\%$, $\Delta T_{\rm shock} = -644$K. The accretion luminosity itself only changes by $\leq 0.1$~dex for these stars. These shifts reflect the expected redistribution of continuum slope under a steeper reddening curve rather than a structural change in the accretion solution. The stellar radius and luminosity remain stable at the subpercent level, and the inferred accretion filling factors shift at the $\leq$10\% level without altering the qualitative separation between weak and strong accretors. We therefore conclude that while the detailed partition between extinction and shock temperature adjusts in response to the adopted $R_V$, the global accretion energetics and principal trends are not driven by the assumed reddening law.
\section{Degeneracies During Line- and Broadband-Fitting}
Early in the development of our fitting framework, we experimented with simultaneously fitting the full broadband SED and all line-sensitive parameters within a single inference step. In that configuration, we found substantial degeneracies present. Because broadband fluxes can be reproduced through multiple combinations of these parameters, the resulting posteriors exhibited extended correlations and multimodal structure, or never converged, making physical interpretation ambiguous. To mitigate this, we adopted a sequential strategy in which line-dominated parameters are constrained primarily by spectral regions whose shapes and depths are insensitive to broadband continuum scaling. By anchoring the line information independently of the global SED shape, we effectively remove the dominant continuum-driven degeneracies before fitting the full broadband energy distribution. Once the line-sensitive quantities are constrained, the broadband fit primarily adjusts continuum components within a restricted parameter space, dramatically reducing covariance between physical components.

We verified convergence and the absence of significant residual degeneracies through inspection of marginalized posterior distributions and full chain evolution at each step. Corner plots show compact, largely unimodal posteriors with only mild correlations in physically expected parameter pairs, such as between extinction and luminosity terms or between disk filling factor and disk temperature. No extended ridgelines or multimodal structures are present in the final fits. Individual chain traces exhibit stable mixing without long-term drift or evidence of competing likelihood maxima. In practice, the posterior structure is well-behaved and approximately Gaussian for most parameters.

Nested sampling was performed using \texttt{dynesty}. The sampler terminates according to its default evidence-based stopping criterion, which monitors the estimated remaining contribution to the Bayesian evidence from the live points. Sampling stops when the predicted remaining log-evidence contribution falls below a specified tolerance relative to the accumulated evidence, ensuring that both the evidence estimate and posterior weights have converged to within the chosen precision. This adaptive termination condition avoids arbitrary fixed-iteration limits and provides a principled convergence criterion tied directly to the evidence calculation.

Because our spectral coverage extends only to 2.5\micron, the disk emission lies primarily on the Rayleigh–Jeans tail for typical dust sublimation temperatures, making the detailed temperature structure poorly constrained. We therefore represent the NIR excess with a single blackbody normalization.

\begin{figure*}
\centering
\includegraphics[width=1\linewidth]{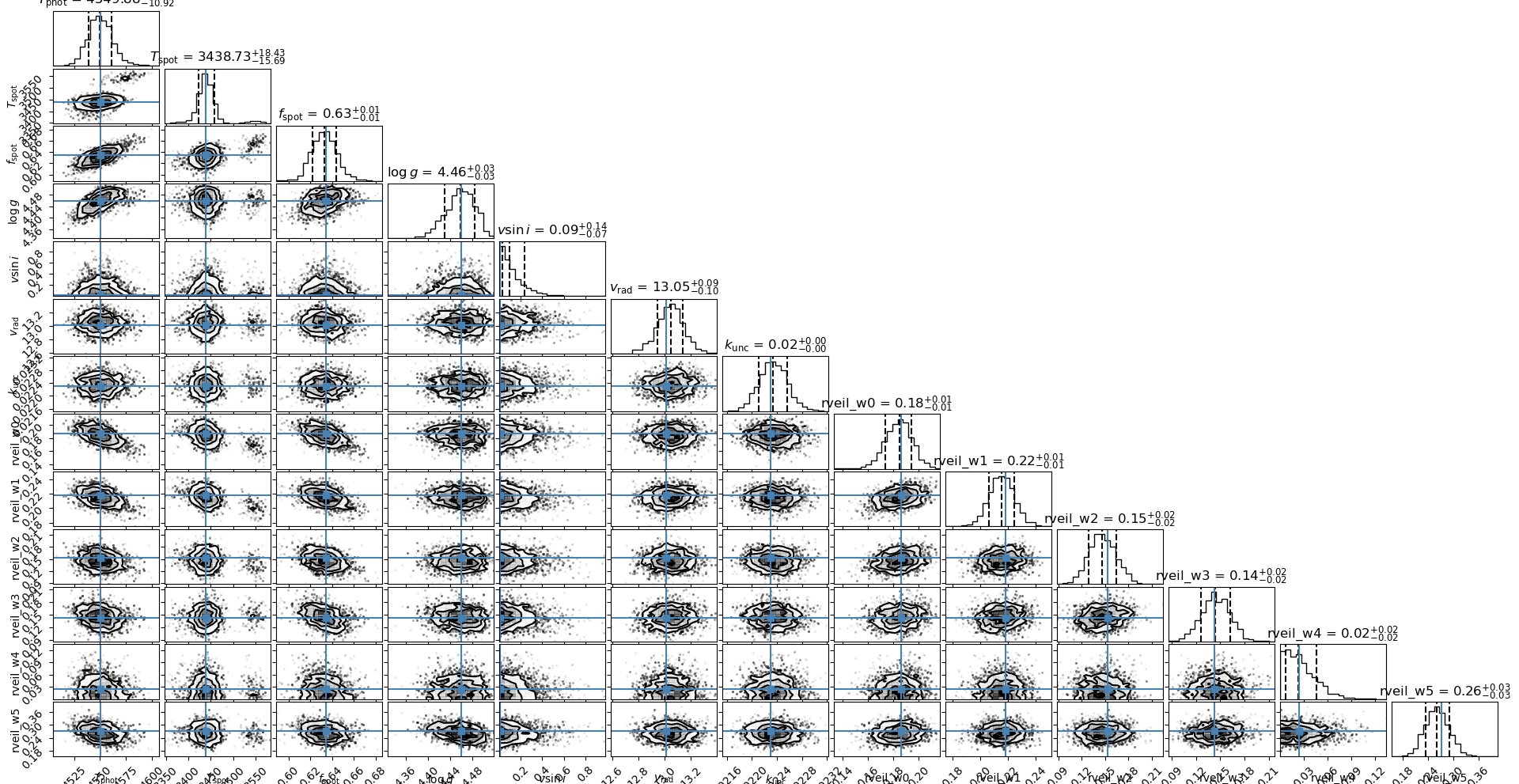}
\caption{\textbf{Corner plot for the line-fit of RECX-11 shown in Figure~\ref{fig:line_fit}.}} \label{fig:corner_lines}
\end{figure*}

\begin{figure*}
\centering
\includegraphics[width=1\linewidth]{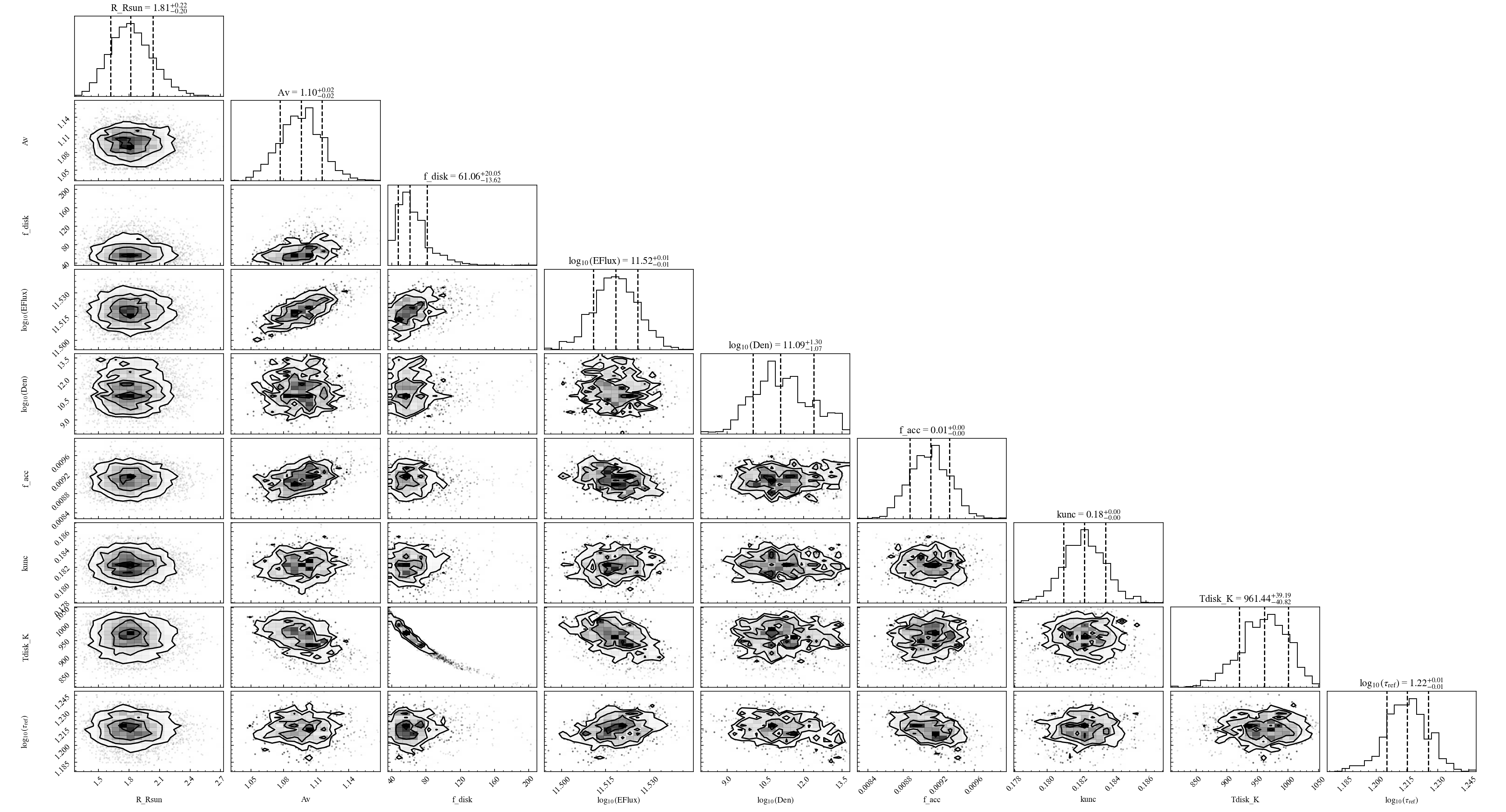}
\caption{\textbf{Corner plot for the broadband-fit of Sz~129 shown in Figure~\ref{fig:fit_acc}}} \label{fig:corner_acc}
\end{figure*}

\begin{deluxetable*}{lcccccccc}
\tablecaption{Best-Fit Atmospheric Parameters (updated spotted/unspotted solutions).\rev{ Stars without $f_{\rm spot}$ and $T_{\rm spot}$ have single-temperature solutions (Section~\ref{sec:lines}). Values of $v\sin i$ below $\sim$10~km~s$^{-1}$ are below the X-Shooter resolution and should be treated as upper limits.}}
\label{tab:line}
\tablehead{
\colhead{Star} &
\colhead{$f_{spot}$} &
\colhead{$T_{phot}$} &
\colhead{$T_{spot}$} &
\colhead{$\log g$} &
\colhead{$T_{eff}$} &
\colhead{$v\sin i$} &
\colhead{$v_r$} &
\colhead{$k_{unc}$} \\
\colhead{} &
\colhead{} &
\colhead{(K)} &
\colhead{(K)} &
\colhead{} &
\colhead{(K)} &
\colhead{(km/s)} &
\colhead{(km/s)} &
\colhead{}
}
\startdata
CHX18N & $0.73\pm0.01$ & $4625\pm15$ & $3363\pm22$ & $4.31\pm0.03$ & 3838 & $15.73\pm0.82$ & $14.11\pm0.30$ & 0.034 \\
CS Cha & $0.68\pm0.01$ & $4557\pm16$ & $3425\pm18$ & $4.25\pm0.03$ & 3901 & $0.04\pm0.14$ & $15.06\pm0.11$ & 0.033 \\
CV Cha & $0.56\pm0.02$ & $5287\pm40$ & $3664\pm41$ & $3.26\pm0.07$ & 4592 & $14.41\pm1.73$ & $16.33\pm0.50$ & 0.048 \\
CVSO 107 & $0.68\pm0.03$ & $4032\pm29$ & $3188\pm15$ & $4.48\pm0.10$ & 3527 & $0.02\pm0.10$ & $12.33\pm0.19$ & 0.043 \\
CVSO 146 & $0.53\pm0.05$ & $4321\pm53$ & $3416\pm43$ & $4.18\pm0.04$ & 3920 & $0.10\pm0.09$ & $14.67\pm0.16$ & 0.040 \\
CVSO 176 & $0.88\pm0.04$ & $3827\pm39$ & $3476\pm16$ & $4.35\pm0.02$ & 3524 & $2.73\pm0.87$ & $5.80\pm0.24$ & 0.037 \\
CVSO 58 & $0.80\pm0.03$ & $4560\pm27$ & $3383\pm32$ & $4.60\pm0.02$ & 3719 & $8.00\pm1.20$ & $18.80\pm0.30$ & 0.040 \\
DE Tau & \nodata & $3586\pm25$ & \nodata & $4.00\pm0.02$ & 3586 & $0.01\pm0.03$ & $13.38\pm0.13$ & 0.044 \\
DK Tau A & $0.76\pm0.02$ & $4528\pm25$ & $3466\pm18$ & $4.38\pm0.03$ & 3809 & $0.04\pm0.11$ & $13.06\pm0.15$ & 0.037 \\
\rev{DM Tau} & \rev{$0.59\pm0.02$} & \rev{$3783\pm12$} & \rev{$3208\pm26$} & \rev{$4.50\pm0.01$} & \rev{3479} & \rev{$0.12\pm0.12$} & \rev{$16.75\pm0.17$} & \rev{0.05} \\
DN Tau & $0.73\pm0.04$ & $4285\pm44$ & $3529\pm37$ & $4.28\pm0.05$ & 3780 & $0.02\pm0.04$ & $17.61\pm0.10$ & 0.048 \\
HD 104237 E & $0.73\pm0.01$ & $4678\pm13$ & $3314\pm20$ & $4.49\pm0.02$ & 3840 & $13.74\pm0.88$ & $0.58\pm0.24$ & 0.041 \\
Hn 5 & \nodata & $3345\pm25$ & \nodata & $4.09\pm0.02$ & 3345 & $0.02\pm0.10$ & $20.25\pm0.01$ & 0.049 \\
IN Cha & $0.79\pm0.01$ & $3546\pm9$ & $2775\pm5$ & $3.28\pm0.01$ & 2991 & $5.96\pm0.32$ & $18.78\pm0.04$ & 0.049 \\
MY Lup & $0.64\pm0.02$ & $4828\pm25$ & $3200\pm24$ & $4.27\pm0.05$ & 4026 & $28.17\pm0.97$ & $16.10\pm0.34$ & 0.032 \\
RECX  11 & $0.63\pm0.01$ & $4548\pm25$ & $3452\pm16$ & $4.45\pm0.03$ & 3967 & $0.00\pm0.13$ & $12.99\pm0.09$ & 0.022 \\
RECX 9 & \nodata & $3005\pm25$ & \nodata & $4.21\pm0.01$ & 3005 & $15.13\pm0.24$ & $10.24\pm0.05$ & 0.049 \\
RX J1556.1-3655 & $0.46\pm0.02$ & $3800\pm8$ & $3200\pm14$ & $4.61\pm0.03$ & 3561 & $0.09\pm0.14$ & $13.15\pm0.15$ & 0.036 \\
RX J1842.9-3532 & $0.70\pm0.01$ & $4501\pm17$ & $3248\pm34$ & $4.57\pm0.03$ & 3765 & $4.48\pm0.97$ & $-4.08\pm0.15$ & 0.024 \\
RX J1852.3-3700 & $0.64\pm0.01$ & $4595\pm11$ & $3426\pm18$ & $4.39\pm0.02$ & 3971 & $0.06\pm0.07$ & $-0.89\pm0.10$ & 0.023 \\
RY Lup & $0.54\pm0.02$ & $4931\pm22$ & $3210\pm23$ & $4.16\pm0.05$ & 4260 & $25.22\pm0.90$ & $0.81\pm0.28$ & 0.026 \\
SSTc2d J160000.6-422158 & $0.58\pm0.02$ & $3345\pm25$ & $2907\pm25$ & $4.10\pm0.01$ & 3114 & $17.86\pm0.27$ & $24.24\pm0.08$ & 0.029 \\
SSTc2d J160830.7-382827 & $0.53\pm0.02$ & $4857\pm22$ & $3666\pm23$ & $4.18\pm0.03$ & 4348 & $0.01\pm0.09$ & $16.19\pm1.11$ & 0.026 \\
SSTc2d J161243.8-381503 & $0.66\pm0.03$ & $4048\pm42$ & $3227\pm26$ & $4.44\pm0.03$ & 3572 & $0.01\pm0.10$ & $-14.53\pm0.13$ & 0.036 \\
SSTc2d J161344.1-373646 & \nodata & $3203\pm25$ & \nodata & $4.54\pm0.01$ & 3203 & $0.01\pm0.16$ & $-13.60\pm0.11$ & 0.049 \\
SY Cha & $0.73\pm0.03$ & $4284\pm44$ & $3284\pm25$ & $4.57\pm0.03$ & 3642 & $0.13\pm0.35$ & $4.98\pm0.14$ & 0.044 \\
Sz 10 & \nodata & $3223\pm25$ & \nodata & $4.22\pm0.02$ & 3223 & $0.03\pm0.12$ & $12.31\pm0.06$ & 0.049 \\
Sz 100 & $0.46\pm0.01$ & $3062\pm2$ & $2509\pm3$ & $3.96\pm0.02$ & 2847 & $12.95\pm0.09$ & $7.77\pm0.04$ & 0.044 \\
Sz 103 & \nodata & $3217\pm25$ & \nodata & $4.30\pm0.01$ & 3217 & $6.11\pm0.43$ & $-19.05\pm0.09$ & 0.044 \\
Sz 104 & $0.33\pm0.02$ & $3046\pm5$ & $2508\pm11$ & $4.06\pm0.01$ & 2900 & $4.35\pm0.48$ & $11.31\pm0.08$ & 0.049 \\
Sz 110 & $0.69\pm0.04$ & $3543\pm41$ & $3200\pm15$ & $4.47\pm0.03$ & 3318 & $0.20\pm0.23$ & $-1.97\pm0.17$ & 0.049 \\
Sz 111 & $0.44\pm0.02$ & $3794\pm80$ & $3229\pm22$ & $4.42\pm0.02$ & 3578 & $0.02\pm0.08$ & $26.80\pm0.11$ & 0.029 \\
Sz 117 & $0.45\pm0.03$ & $3654\pm9$ & $3250\pm24$ & $4.45\pm0.02$ & 3489 & $0.18\pm0.24$ & $-2.93\pm0.10$ & 0.030 \\
Sz 129 & $0.60\pm0.02$ & $4099\pm21$ & $3156\pm22$ & $4.23\pm0.03$ & 3624 & $0.01\pm0.10$ & $-12.81\pm0.23$ & 0.033 \\
Sz 130 & $0.72\pm0.01$ & $3755\pm11$ & $2928\pm7$ & $4.32\pm0.02$ & 3228 & $0.03\pm0.06$ & $22.80\pm0.07$ & 0.041 \\
Sz 19 & $0.56\pm0.01$ & $5548\pm24$ & $3161\pm61$ & $3.95\pm0.05$ & 4663 & $23.53\pm1.11$ & $3.81\pm0.39$ & 0.028 \\
\rev{Sz 66} & \nodata & \rev{$3170\pm25$} & \nodata & \rev{$4.05\pm0.02$} & \rev{3170} & \rev{$2.55\pm0.68$} & \rev{$-3.85\pm0.12$} & \rev{0.05} \\
Sz 68 & $0.56\pm0.02$ & $4625\pm26$ & $3199\pm24$ & $3.79\pm0.04$ & 4015 & $34.58\pm0.82$ & $19.51\pm0.37$ & 0.032 \\
\rev{Sz 69} & \nodata & \rev{$3346\pm25$} & \nodata & \rev{$3.87\pm0.02$} & \rev{3346} & \rev{$10.95\pm0.46$} & \rev{$-9.87\pm0.15$} & \rev{0.05} \\
Sz 71 & $0.87\pm0.01$ & $4044\pm44$ & $3202\pm6$ & $4.50\pm0.02$ & 3352 & $0.17\pm0.28$ & $-11.12\pm0.24$ & 0.049 \\
Sz 75 & $0.71\pm0.03$ & $4643\pm27$ & $3703\pm14$ & $4.01\pm0.03$ & 4047 & $0.02\pm0.16$ & $-13.27\pm0.10$ & 0.037 \\
Sz 82 & $0.56\pm0.02$ & $4236\pm35$ & $3088\pm69$ & $4.13\pm0.07$ & 3725 & $0.29\pm0.17$ & $9.47\pm0.21$ & 0.025 \\
Sz 84 & $0.31\pm0.01$ & $3160\pm5$ & $2410\pm22$ & $4.28\pm0.02$ & 2984 & $1.21\pm0.21$ & $-8.11\pm0.21$ & 0.049 \\
Sz 97 & \nodata & $3310\pm25$ & \nodata & $4.32\pm0.02$ & 3310 & $13.81\pm0.60$ & $-11.13\pm0.19$ & 0.037 \\
Sz 98 & $0.80\pm0.01$ & $4529\pm18$ & $3277\pm15$ & $4.81\pm0.03$ & 3644 & $5.78\pm1.06$ & $-14.07\pm0.23$ & 0.040 \\
Sz 99 & \nodata & $3204\pm25$ & \nodata & $4.14\pm0.02$ & 3204 & $2.34\pm0.78$ & $5.45\pm0.21$ & 0.049 \\
TX Ori & $0.73\pm0.02$ & $4592\pm15$ & $3343\pm27$ & $4.25\pm0.05$ & 3812 & $5.59\pm0.09$ & $24.78\pm0.26$ & 0.034 \\
V505 Ori & \nodata & $3727\pm13$ & \nodata & $4.32\pm0.05$ & 3727 & $2.28\pm1.42$ & $25.93\pm0.32$ & 0.047 \\
VZ Cha & \nodata & $3688\pm14$ & \nodata & $4.20\pm0.02$ & 3688 & $0.01\pm0.21$ & $15.05\pm0.15$ & 0.037 \\
WZ Cha & \nodata & $3364\pm25$ & \nodata & $4.06\pm0.02$ & 3364 & $0.00\pm0.08$ & $12.80\pm0.06$ & 0.049 \\
XX Cha & $0.63\pm0.03$ & $3701\pm24$ & $2789\pm22$ & $3.83\pm0.03$ & 3220 & $0.13\pm0.07$ & $20.07\pm0.15$ & 0.050 \\
\enddata
\end{deluxetable*}
\tabletypesize{\tiny}

\begin{deluxetable*}{lcccccccccc}
\tablecaption{Best-Fit Accretion and Luminosity Parameters.}
\label{tab:acc}
\tablehead{
\colhead{Star} &
\colhead{$R$} &
\colhead{$A_V$} &
\colhead{$f_{\mathrm{disk}}$} &
\colhead{$f_{\mathrm{acc}}$} &
\colhead{$T_{\mathrm{disk}}$} &
\colhead{$L_\star$} &
\colhead{$L_{\mathrm{acc}}$} &
\colhead{$L_{\mathrm{phot}}$} &
\colhead{$L_{\mathrm{spot}}$} &
\colhead{$T_{\mathrm{shock}}$} \\
\colhead{} &
\colhead{($R_\odot$)} &
\colhead{(mag)} &
\colhead{} &
\colhead{} &
\colhead{(K)} &
\colhead{($L_\odot$)} &
\colhead{($L_\odot$)} &
\colhead{($L_\odot$)} &
\colhead{($L_\odot$)} &
\colhead{(K)}
}
\startdata
CHX18N & $2.44^{+0.30}_{-0.26}$ & $0.27\pm0.01$ & $11.190^{+0.260}_{-0.240}$ & $0.0830\pm0.0003$ & $1514\pm8$ & $0.918^{+0.239}_{-0.183}$ & $0.219^{+0.057}_{-0.044}$ & $0.602^{+0.156}_{-0.120}$ & $0.316^{+0.082}_{-0.063}$ & $4720^{+29}_{-25}$ \\
CSCha & $2.60^{+0.32}_{-0.28}$ & $0.22\pm0.01$ & $428.830^{+343.970}_{-325.830}$ & $0.0400^{+0.0023}_{-0.0018}$ & $289^{+118}_{-130}$ & $1.391^{+0.025}_{-0.055}$ & $0.195^{+0.008}_{-0.009}$ & $0.828^{+0.015}_{-0.032}$ & $0.564^{+0.010}_{-0.022}$ & $5394^{+30}_{-32}$ \\
CVCha & $3.39^{+0.42}_{-0.37}$ & $1.51\pm0.01$ & $34.650^{+1.430}_{-1.410}$ & $0.0620^{+0.0020}_{-0.0019}$ & $1509\pm16$ & $4.468^{+1.138}_{-0.898}$ & $2.308^{+0.602}_{-0.470}$ & $3.435^{+0.875}_{-0.690}$ & $1.033^{+0.263}_{-0.207}$ & $7744^{+47}_{-42}$ \\
CVSO107 & $1.79^{+0.22}_{-0.19}$ & $1.05\pm0.01$ & $35.850^{+4.280}_{-4.760}$ & $0.0090\pm0.0001$ & $1060^{+27}_{-22}$ & $0.440^{+0.108}_{-0.085}$ & $0.163^{+0.040}_{-0.032}$ & $0.238^{+0.059}_{-0.046}$ & $0.202^{+0.050}_{-0.039}$ & $9062^{+55}_{-49}$ \\
CVSO146 & $1.92^{+0.23}_{-0.21}$ & $0.74\pm0.01$ & $36.580^{+6.200}_{-5.120}$ & $0.0140\pm0.0003$ & $1087^{+30}_{-26}$ & $0.769^{+0.190}_{-0.153}$ & $0.146^{+0.037}_{-0.029}$ & $0.534^{+0.132}_{-0.106}$ & $0.235^{+0.058}_{-0.047}$ & $7662\pm44$ \\
CVSO176 & $1.22^{+0.15}_{-0.13}$ & $0.88\pm0.04$ & $15.530^{+0.510}_{-0.490}$ & $0.0080^{+0.0004}_{-0.0003}$ & $1720^{+22}_{-23}$ & $0.204^{+0.049}_{-0.039}$ & $0.024^{+0.006}_{-0.005}$ & $0.034^{+0.008}_{-0.006}$ & $0.170^{+0.041}_{-0.032}$ & $7120^{+43}_{-39}$ \\
CVSO58 & $1.56^{+0.19}_{-0.17}$ & $1.37^{+0.01}_{-0.02}$ & $19.760^{+0.520}_{-0.670}$ & $0.0110^{+0.0003}_{-0.0002}$ & $1470^{+10}_{-14}$ & $0.413^{+0.100}_{-0.080}$ & $0.171^{+0.042}_{-0.033}$ & $0.186^{+0.045}_{-0.036}$ & $0.227^{+0.055}_{-0.044}$ & $9243^{+54}_{-52}$ \\
DETau & $2.23^{+0.28}_{-0.24}$ & $1.22\pm0.02$ & $102.720^{+47.730}_{-26.510}$ & $0.0080\pm0.0003$ & $911^{+40}_{-47}$ & $0.737^{+0.188}_{-0.148}$ & $0.136^{+0.035}_{-0.028}$ & \nodata & \nodata & $8479^{+49}_{-48}$ \\
DKTauA & $2.18^{+0.27}_{-0.24}$ & $1.62\pm0.03$ & $10.340^{+0.220}_{-0.190}$ & $0.0400^{+0.0014}_{-0.0012}$ & $1935^{+15}_{-16}$ & $0.891^{+0.220}_{-0.175}$ & $0.557^{+0.139}_{-0.112}$ & $0.426^{+0.105}_{-0.084}$ & $0.465^{+0.115}_{-0.092}$ & $7675^{+45}_{-87}$ \\
DMTau & $1.31^{+0.16}_{-0.15}$ & $0.77\pm0.01$ & $474.550^{+338.000}_{-348.150}$ & $0.0130\pm0.0003$ & $282^{+122}_{-127}$ & $0.222^{+0.055}_{-0.045}$ & $0.058^{+0.015}_{-0.012}$ & $0.126^{+0.031}_{-0.026}$ & $0.096^{+0.024}_{-0.020}$ & $7329^{+43}_{-41}$ \\
DNTau & $2.01^{+0.25}_{-0.22}$ & $1.01\pm0.01$ & $97.860^{+50.990}_{-25.350}$ & $0.0340^{+0.0009}_{-0.0010}$ & $778^{+30}_{-38}$ & $0.731^{+0.186}_{-0.148}$ & $0.196^{+0.050}_{-0.040}$ & $0.325^{+0.083}_{-0.066}$ & $0.406^{+0.103}_{-0.082}$ & $6546^{+40}_{-36}$ \\
HD104237E & $1.48^{+0.18}_{-0.16}$ & $1.20^{+0.01}_{-0.03}$ & $20.150^{+0.220}_{-2.780}$ & $0.0810^{+0.0007}_{-0.0005}$ & $1619^{+56}_{-5}$ & $0.420^{+0.107}_{-0.084}$ & $0.107^{+0.027}_{-0.022}$ & $0.249^{+0.064}_{-0.050}$ & $0.171^{+0.044}_{-0.034}$ & $5100^{+30}_{-29}$ \\
Hn5 & $1.56^{+0.19}_{-0.17}$ & $2.71\pm0.02$ & $489.380^{+337.660}_{-357.170}$ & $0.0020\pm0.0001$ & $479^{+76}_{-251}$ & $0.272^{+0.068}_{-0.054}$ & $0.055^{+0.014}_{-0.011}$ & \nodata & \nodata & $11090^{+126}_{-129}$ \\
INCha & $1.91^{+0.24}_{-0.21}$ & $1.01^{+0.02}_{-0.01}$ & $430.950^{+328.570}_{-286.120}$ & $0.0070\pm0.0004$ & $293^{+83}_{-108}$ & $0.256^{+0.065}_{-0.051}$ & $0.014^{+0.004}_{-0.003}$ & $0.108^{+0.027}_{-0.021}$ & $0.149^{+0.038}_{-0.029}$ & $5442^{+33}_{-30}$ \\
MYLup & $2.26^{+0.28}_{-0.24}$ & $0.42^{+0.01}_{-0.01}$ & $31.900^{+1.530}_{-2.330}$ & $0.0800^{+0.0005}_{-0.0004}$ & $1083^{+9}_{-5}$ & $1.192^{+0.298}_{-0.232}$ & $0.192^{+0.048}_{-0.037}$ & $0.886^{+0.221}_{-0.172}$ & $0.306^{+0.077}_{-0.060}$ & $4775^{+26}_{-29}$ \\
RECX11 & $1.59^{+0.20}_{-0.17}$ & $0.12^{+0.01}_{-0.01}$ & $91.600^{+8.070}_{-36.870}$ & $0.0800\pm0.0007$ & $897^{+72}_{-14}$ & $0.552^{+0.144}_{-0.112}$ & $0.102^{+0.027}_{-0.021}$ & $0.353^{+0.092}_{-0.071}$ & $0.200^{+0.052}_{-0.040}$ & $4873^{+29}_{-27}$ \\
RECX9 & $1.20^{+0.15}_{-0.13}$ & $0.19\pm0.01$ & $511.480^{+308.750}_{-338.330}$ & $0.0004\pm0.0001$ & $241^{+124}_{-94}$ & $0.105^{+0.002}_{-0.004}$ & $0.001\pm0.001$ & \nodata & \nodata & $7090^{+40}_{-41}$ \\
RXJ1556.1-3655 & $1.49^{+0.18}_{-0.16}$ & $1.09\pm0.03$ & $386.020^{+433.090}_{-276.700}$ & $0.0110\pm0.0002$ & $641^{+96}_{-45}$ & $0.313^{+0.080}_{-0.063}$ & $0.203^{+0.052}_{-0.042}$ & $0.218^{+0.055}_{-0.044}$ & $0.095^{+0.024}_{-0.019}$ & $9927^{+58}_{-56}$ \\
RXJ1842.9-3532 & $1.82^{+0.23}_{-0.19}$ & $0.53\pm0.01$ & $22.970^{+1.130}_{-1.120}$ & $0.0090\pm0.0001$ & $1341\pm15$ & $0.588^{+0.151}_{-0.117}$ & $0.150^{+0.039}_{-0.030}$ & $0.359^{+0.092}_{-0.071}$ & $0.229^{+0.059}_{-0.046}$ & $8650^{+52}_{-48}$ \\
RXJ1852.3-3700 & $1.51^{+0.19}_{-0.16}$ & $0.30\pm0.01$ & $508.760^{+337.090}_{-333.210}$ & $0.0690^{+0.0014}_{-0.0017}$ & $327^{+152}_{-145}$ & $0.500^{+0.127}_{-0.099}$ & $0.115^{+0.029}_{-0.023}$ & $0.323^{+0.082}_{-0.064}$ & $0.178^{+0.045}_{-0.035}$ & $5342^{+33}_{-29}$ \\
RYLup & $2.47^{+0.31}_{-0.27}$ & $0.37\pm0.00$ & $169.400^{+6.060}_{-10.490}$ & $0.0799^{+0.0007}_{-0.0009}$ & $1014^{+12}_{-7}$ & $1.785^{+0.030}_{-0.065}$ & $0.359^{+0.008}_{-0.013}$ & $1.472^{+0.025}_{-0.054}$ & $0.313^{+0.005}_{-0.011}$ & $5344\pm31$ \\
SSTc2dJ160000.6-422158 & $1.01^{+0.12}_{-0.11}$ & $0.90\pm0.01$ & $503.670^{+324.810}_{-337.500}$ & $0.0700^{+0.0039}_{-0.0043}$ & $245^{+107}_{-102}$ & $0.085^{+0.021}_{-0.017}$ & $0.004\pm0.001$ & $0.047^{+0.012}_{-0.009}$ & $0.037^{+0.009}_{-0.007}$ & $4380^{+27}_{-24}$ \\
SSTc2dJ160830.7-382827 & $1.87^{+0.23}_{-0.20}$ & $0.02\pm0.01$ & $597.400^{+16.030}_{-33.460}$ & $0.0830\pm0.0005$ & $647\pm3$ & $1.106^{+0.277}_{-0.217}$ & $0.144^{+0.036}_{-0.028}$ & $0.808^{+0.203}_{-0.158}$ & $0.298^{+0.075}_{-0.058}$ & $5104^{+29}_{-30}$ \\
SSTc2dJ161243.8-381503 & $1.53^{+0.19}_{-0.17}$ & $0.86\pm0.01$ & $498.380^{+329.830}_{-360.980}$ & $0.0190^{+0.0009}_{-0.0008}$ & $262^{+124}_{-117}$ & $0.336^{+0.085}_{-0.068}$ & $0.037^{+0.009}_{-0.008}$ & $0.187^{+0.047}_{-0.038}$ & $0.149^{+0.038}_{-0.030}$ & $5673^{+33}_{-32}$ \\
SSTc2dJ161344.1-373646 & $0.49^{+0.06}_{-0.05}$ & $0.47^{+0.06}_{-0.04}$ & $4.450^{+0.480}_{-0.380}$ & $0.0040\pm0.0001$ & $1598^{+43}_{-51}$ & $0.023^{+0.006}_{-0.004}$ & $0.004\pm0.001$ & \nodata & \nodata & $8769^{+100}_{-102}$ \\
SYCha & $2.15^{+0.27}_{-0.23}$ & $1.72\pm0.01$ & $26.230^{+108.980}_{-12.180}$ & $0.0300^{+0.0002}_{-0.0003}$ & $760^{+64}_{-138}$ & $0.720^{+0.185}_{-0.145}$ & $0.799^{+0.208}_{-0.164}$ & $0.370^{+0.095}_{-0.074}$ & $0.350^{+0.090}_{-0.070}$ & $8997\pm52$ \\
SZ10 & $1.17^{+0.14}_{-0.13}$ & $1.18\pm0.02$ & $234.290^{+435.460}_{-149.910}$ & $0.0030\pm0.0001$ & $670^{+82}_{-66}$ & $0.132^{+0.032}_{-0.026}$ & $0.013^{+0.003}_{-0.002}$ & \nodata & \nodata & $7786^{+46}_{-44}$ \\
Sz100 & $1.32^{+0.16}_{-0.14}$ & $0.23\pm0.01$ & $255.110^{+136.100}_{-112.220}$ & $0.0240^{+0.0024}_{-0.0023}$ & $326^{+47}_{-45}$ & $0.103^{+0.026}_{-0.021}$ & $0.000\pm0.000$ & $0.074^{+0.019}_{-0.015}$ & $0.029^{+0.007}_{-0.006}$ & $15856^{+180}_{-185}$ \\
SZ103 & $1.12^{+0.14}_{-0.12}$ & $1.98^{+0.01}_{-0.02}$ & $395.310^{+197.250}_{-90.840}$ & $0.0040^{+0.0002}_{-0.0001}$ & $659^{+14}_{-26}$ & $0.119^{+0.030}_{-0.023}$ & $0.009\pm0.002$ & \nodata & \nodata & $7395^{+41}_{-44}$ \\
Sz104 & $1.14^{+0.14}_{-0.12}$ & $0.53\pm0.01$ & $455.480^{+392.160}_{-337.440}$ & $0.0040\pm0.0002$ & $274^{+117}_{-112}$ & $0.083^{+0.020}_{-0.016}$ & $0.002^{+0.001}_{-0.001}$ & $0.067^{+0.017}_{-0.013}$ & $0.015^{+0.004}_{-0.003}$ & $5907\pm34$ \\
Sz110 & $1.50^{+0.19}_{-0.16}$ & $1.33\pm0.01$ & $462.950^{+323.230}_{-313.110}$ & $0.0060^{+0.0002}_{-0.0001}$ & $282^{+116}_{-120}$ & $0.244^{+0.062}_{-0.048}$ & $0.039^{+0.010}_{-0.008}$ & $0.098^{+0.025}_{-0.019}$ & $0.146^{+0.037}_{-0.029}$ & $8158^{+47}_{-46}$ \\
Sz111 & $1.30^{+0.16}_{-0.14}$ & $1.04\pm0.01$ & $433.430^{+403.740}_{-306.760}$ & $0.0130\pm0.0003$ & $271^{+119}_{-110}$ & $0.243^{+0.061}_{-0.049}$ & $0.036^{+0.009}_{-0.007}$ & $0.171^{+0.043}_{-0.035}$ & $0.072^{+0.018}_{-0.015}$ & $6825\pm39$ \\
Sz117 & $1.25^{+0.16}_{-0.14}$ & $1.01\pm0.01$ & $57.160^{+29.300}_{-18.000}$ & $0.0060\pm0.0002$ & $858^{+43}_{-44}$ & $0.205^{+0.052}_{-0.041}$ & $0.020^{+0.005}_{-0.004}$ & $0.135^{+0.035}_{-0.027}$ & $0.070^{+0.018}_{-0.014}$ & $7272^{+41}_{-43}$ \\
Sz129 & $1.86^{+0.23}_{-0.20}$ & $1.17\pm0.01$ & $83.450^{+19.260}_{-12.220}$ & $0.0080\pm0.0001$ & $907^{+20}_{-26}$ & $0.532^{+0.136}_{-0.107}$ & $0.150^{+0.039}_{-0.030}$ & $0.349^{+0.089}_{-0.070}$ & $0.183^{+0.047}_{-0.037}$ & $8975^{+53}_{-50}$ \\
Sz130 & $1.51^{+0.19}_{-0.16}$ & $0.98\pm0.01$ & $489.710^{+354.770}_{-359.080}$ & $0.0050\pm0.0002$ & $247^{+103}_{-100}$ & $0.219^{+0.056}_{-0.044}$ & $0.014^{+0.004}_{-0.003}$ & $0.112^{+0.029}_{-0.023}$ & $0.107^{+0.027}_{-0.022}$ & $6530^{+37}_{-38}$ \\
Sz19 & $4.07^{+0.51}_{-0.44}$ & $1.70\pm0.01$ & $26.350^{+0.510}_{-0.080}$ & $0.0800^{+0.0004}_{-0.0003}$ & $1580\pm2$ & $6.901^{+1.777}_{-1.386}$ & $1.586^{+0.410}_{-0.319}$ & $6.076^{+1.565}_{-1.220}$ & $0.824^{+0.212}_{-0.166}$ & $6040^{+36}_{-34}$ \\
Sz66 & $1.82^{+0.23}_{-0.20}$ & $1.72\pm0.02$ & $42.130^{+69.120}_{-28.930}$ & $0.0080\pm0.0004$ & $753^{+117}_{-85}$ & $0.298^{+0.075}_{-0.059}$ & $0.022^{+0.006}_{-0.005}$ & \nodata & \nodata & $6022^{+33}_{-36}$ \\
Sz68 & $4.15^{+0.52}_{-0.45}$ & $0.70\pm0.01$ & $41.520^{+0.530}_{-0.490}$ & $0.0790\pm0.0003$ & $1128^{+5}_{-3}$ & $3.963^{+0.760}_{-0.633}$ & $0.658^{+0.126}_{-0.105}$ & $3.063^{+0.588}_{-0.489}$ & $0.899^{+0.173}_{-0.144}$ & $4807\pm28$ \\
Sz69 & $1.50^{+0.19}_{-0.16}$ & $2.97\pm0.01$ & $103.460^{+0.220}_{-3.210}$ & $0.0020\pm0.0000$ & $869^{+6}_{-1}$ & $0.253^{+0.060}_{-0.047}$ & $0.149^{+0.035}_{-0.028}$ & \nodata & \nodata & $20220^{+120}_{-113}$ \\
Sz71 & $1.92^{+0.24}_{-0.21}$ & $1.35^{+0.01}_{-0.02}$ & $165.730^{+486.910}_{-155.140}$ & $0.0070\pm0.0002$ & $584^{+249}_{-218}$ & $0.415^{+0.106}_{-0.085}$ & $0.049^{+0.013}_{-0.010}$ & $0.113^{+0.029}_{-0.023}$ & $0.303^{+0.077}_{-0.062}$ & $6952\pm40$ \\
Sz75 & $2.53^{+0.31}_{-0.28}$ & $0.87\pm0.01$ & $48.950^{+1.180}_{-1.290}$ & $0.0140\pm0.0002$ & $1430\pm9$ & $1.523^{+0.380}_{-0.305}$ & $0.399^{+0.100}_{-0.081}$ & $0.761^{+0.190}_{-0.152}$ & $0.763^{+0.190}_{-0.153}$ & $8483^{+50}_{-48}$ \\
Sz82 & $2.14^{+0.26}_{-0.23}$ & $1.42\pm0.01$ & $27.210^{+0.600}_{-0.620}$ & $0.0200\pm0.0002$ & $1429\pm8$ & $0.782^{+0.199}_{-0.154}$ & $0.447^{+0.113}_{-0.090}$ & $0.575^{+0.147}_{-0.114}$ & $0.207^{+0.053}_{-0.041}$ & $8717\pm50$ \\
Sz84 & $1.57^{+0.20}_{-0.17}$ & $1.26\pm0.01$ & $458.390^{+387.940}_{-310.510}$ & $0.0030\pm0.0002$ & $264^{+100}_{-103}$ & $0.176^{+0.043}_{-0.034}$ & $0.007^{+0.002}_{-0.001}$ & $0.152^{+0.037}_{-0.029}$ & $0.024^{+0.006}_{-0.005}$ & $6851^{+81}_{-77}$ \\
Sz97 & $1.17^{+0.14}_{-0.13}$ & $0.89\pm0.01$ & $428.350^{+386.880}_{-310.850}$ & $0.0060\pm0.0002$ & $244^{+106}_{-101}$ & $0.146^{+0.037}_{-0.029}$ & $0.011^{+0.003}_{-0.002}$ & \nodata & \nodata & $7022^{+39}_{-42}$ \\
Sz98 & $1.96^{+0.24}_{-0.22}$ & $1.30\pm0.02$ & $19.150^{+1.320}_{-1.370}$ & $0.0220^{+0.0010}_{-0.0009}$ & $1394^{+24}_{-22}$ & $0.600^{+0.151}_{-0.121}$ & $0.118^{+0.030}_{-0.024}$ & $0.285^{+0.072}_{-0.057}$ & $0.315^{+0.079}_{-0.064}$ & $6263^{+37}_{-71}$ \\
Sz99 & $0.72^{+0.09}_{-0.08}$ & $1.77\pm0.01$ & $349.980^{+35.360}_{-24.950}$ & $0.0030\pm0.0001$ & $625^{+5}_{-7}$ & $0.048^{+0.012}_{-0.009}$ & $0.009\pm0.002$ & \nodata & \nodata & $9836^{+58}_{-56}$ \\
TXOri & $4.10^{+0.50}_{-0.45}$ & $0.70\pm0.01$ & $44.840^{+3.080}_{-2.590}$ & $0.0450^{+0.0017}_{-0.0018}$ & $1231^{+14}_{-17}$ & $3.145^{+0.052}_{-0.115}$ & $0.644^{+0.025}_{-0.027}$ & $1.783^{+0.029}_{-0.065}$ & $1.362^{+0.022}_{-0.050}$ & $5570\pm32$ \\
V505Ori & $1.35^{+0.17}_{-0.15}$ & $0.97\pm0.03$ & $67.570^{+1.440}_{-1.380}$ & $0.0070^{+0.0004}_{-0.0003}$ & $1516^{+9}_{-10}$ & $0.309^{+0.074}_{-0.059}$ & $0.045^{+0.011}_{-0.009}$ & \nodata & \nodata & $8026^{+48}_{-44}$ \\
VZCha & $1.46^{+0.18}_{-0.16}$ & $0.78\pm0.04$ & $32.690^{+0.630}_{-0.650}$ & $0.0760\pm0.0023$ & $1762\pm12$ & $0.349^{+0.088}_{-0.071}$ & $0.380^{+0.099}_{-0.078}$ & \nodata & \nodata & $7284\pm84$ \\
WZCha & $1.45^{+0.18}_{-0.16}$ & $1.87\pm0.01$ & $916.640^{+20.260}_{-30.660}$ & $0.0220^{+0.0004}_{-0.0006}$ & $412\pm12$ & $0.241^{+0.061}_{-0.049}$ & $0.079^{+0.020}_{-0.016}$ & \nodata & \nodata & $17834^{+107}_{-98}$ \\
XXCha & $2.08^{+0.26}_{-0.22}$ & $1.95\pm0.01$ & $214.130^{+16.300}_{-14.720}$ & $0.0040\pm0.001$ & $635^{+2}_{-3}$ & $0.415^{+0.106}_{-0.081}$ & $0.183^{+0.047}_{-0.036}$ & $0.269^{+0.069}_{-0.053}$ & $0.146^{+0.037}_{-0.029}$ & $10769^{+60}_{-64}$ \\
\enddata
\end{deluxetable*}

\FloatBarrier
\bibliography{spots_working.bib}{}
\bibliographystyle{aasjournalv7}

\end{document}